\documentclass[aps,singlecolumn,prd,preprintnumbers,superscriptaddress,nolongbibliography,nofootinbib]{revtex4-2}
\usepackage{hyperref}
\hypersetup{colorlinks=true,linkcolor=purple,anchorcolor=blue,citecolor=blue, filecolor=blue,urlcolor=blue,bookmarksnumbered=true,
	pdfview=FitB
}
\usepackage{slashed}
\usepackage{ragged2e}
\usepackage[justification=centering]{caption}
\usepackage{subcaption}
\usepackage{color}
\usepackage{xcolor}
\usepackage{amsmath}
\usepackage{ulem}
\usepackage{csquotes}
\colorlet{purple1}{blue!70!red}
\colorlet{darkred}{red!50!black}
\usepackage{graphicx}
\usepackage{psfrag}
\usepackage{color}
\usepackage{comment}
\usepackage{amssymb}
\usepackage{amsmath}
\usepackage{epstopdf}
\usepackage{epsf}
\usepackage{subcaption}
\usepackage{cancel}

\usepackage{natbib}

\newcommand{\nslash}{\kern 0.2 em n\kern -0.50em /}
\newcommand{\kslash}{\kern 0.2 em k\kern -0.45em /}
\newcommand{\lslash}{\kern 0.2 em l\kern -0.50em /}
\newcommand{\pslash}{\kern 0.2 em p\kern -0.50em /}
\newcommand{\Sslash}{\kern 0.2 em S\kern -0.50em /}
\newcommand{\Pslash}{\kern 0.2 em P\kern -0.50em /}
\newcommand{\Dslash}{\kern 0.2 em D\kern -0.65em /\kern 0.15em}

\newcommand{\be}{\begin{eqnarray}}
\newcommand{\ee}{\end{eqnarray}}

\begin{document}

\title{Probing quark orbital angular momentum with GTMDs in exclusive \(\pi^0\) production}

\author{Kauship Saha}
\email{kauships24@iitk.ac.in}
\affiliation{Department of Physics, Indian Institute of Technology Kanpur, Kanpur-208016, India}

\author{Bheemsehan Gurjar}
	\email{gbheem@ustc.edu.cn} 
	\affiliation{University of Science and Technology of China, Hefei, Anhui 230026, China}  


\begin{abstract}
We investigate the $\sin 2\phi$ azimuthal spin asymmetry in exclusive $\pi^0$ electroproduction at the Electron-Ion Collider (EIC) and the Electron-Ion Collider in China (EicC) energies as a probe of quark orbital angular momentum (OAM) through generalized transverse-momentum distributions (GTMDs). The asymmetry arises from the correlation between the transverse momentum of the scattered electron and the transverse momentum transfer to the recoiling proton. Within a light-front spectator model based
on the soft-wall AdS/QCD framework, we compute the $\sin 2\phi$ asymmetry and show its dependence on the skewness parameter at EIC and EicC kinematics. We find that the asymmetry is sizable and remains negative over the kinematic regions considered, indicating a potentially measurable sensitivity to quark OAM. As a validation of the model, we also calculate the unpolarized cross-section for exclusive $\pi^0$ electroproduction in the kinematic region explored by the CLAS experiment at Jefferson Lab and obtain good agreement with the available data. These results support the applicability of the model for studying OAM-sensitive observables and motivate exclusive $\pi^0$ electroproduction as a promising channel for probing quark orbital dynamics at future EIC and EicC measurements.
\end{abstract}

\date{\today}

\maketitle

\section{Introduction}
A fundamental unresolved challenge in modern hadron physics is to understand how the spin of the proton emerges from the coupled dynamics of quark and gluon spin and orbital angular momentum (OAM). Although Quantum Chromodynamics (QCD) provides the fundamental framework for the strong interaction, a complete quantitative decomposition of the proton spin into experimentally accessible quark and gluon contributions remains elusive~\cite{Ji:2020ena,Hatta:2026txn,Aidala:2012mv,Deur:2018roz}. In the early parton-model picture, the proton spin was expected to be dominated by the helicity of its constituent quarks, with negligible contributions from gluon spin and partonic OAM~\cite{Feynman:1969ej}. This simple picture was challenged by the pioneering polarized deep-inelastic scattering (DIS) measurements of the European Muon Collaboration (EMC), which revealed that quark helicity accounts for only a relatively small fraction of the proton spin, giving rise to the long-standing ``proton spin puzzle''~\cite{EuropeanMuon:1987isl,EuropeanMuon:1989yki}. Understanding the remaining spin contribution, in particular the role of quark and gluon OAM, therefore remains a central objective of QCD~\cite{Accardi:2012qut}.

For a relativistic bound state such as the proton, several spin decompositions have been formulated in QCD, most notably those proposed by Ji~\cite{Ji:1996ek} and Jaffe and Manohar~\cite{Jaffe:1989jz}. These decompositions differ in their treatment of partonic OAM, corresponding to kinetic and canonical OAM, respectively. Their difference is associated with the so-called ``potential angular momentum'', which reflects the role of gauge-field interactions in separating the kinetic and canonical orbital motion of partons~\cite{Leader:2013jra}. The kinetic OAM can be accessed through generalized parton distributions (GPDs) via Ji's sum rule~\cite{Ji:1996nm}. In contrast, canonical OAM is naturally connected to generalized transverse-momentum-dependent distributions (GTMDs), which provide a multidimensional description of partonic correlations by retaining both transverse-momentum and transverse-position information~\cite{Meissner:2009ww,Lorce:2011ni}. GTMDs are often referred to as the ``mother distributions'' of GPDs and transverse momentum distributions (TMDs), while their Fourier transforms with respect to the transverse momentum transfer provide access to partonic Wigner distributions~\cite{Lorce:2011kd,Ji:2003ak,Belitsky:2003nz}. In particular, the GTMD $F_{1,4}$ provides a direct theoretical connection between the multidimensional partonic structure of the nucleon and its canonical OAM
~\cite{Lorce:2011kd}. 
This connection is particularly relevant in the Jaffe--Manohar decomposition of the nucleon spin, in which the proton spin is expressed in terms of the intrinsic spin and canonical OAM contributions of quarks and gluons
\begin{align}
\frac{1}{2}
=
\frac{1}{2}\Delta\Sigma
+\Delta G
+\ell_q
+\ell_g\,.
\end{align}
where $\Delta\Sigma$ and $\Delta G$ denote the total quark and gluon helicity contributions, respectively, while $\ell_q$ and $\ell_g$ represent their corresponding canonical OAM contributions.

Considerable progress has been made in understanding the proton spin structure through global QCD analyses, RHIC measurements, lattice-QCD calculations, and phenomenological studies, which have established gluon helicity as a substantial contributor to the proton spin~\cite{STAR:2014wox,STAR:2019yqm,CLQCD:2025dod,HadStruc:2022yaw,Bhattacharya:2024wtg,Khan:2022vot,Constantinou:2020pek,Alexandrou:2020sml,Liu:2021lke,deFlorian:2014yva,Nocera:2026est,Cruz-Martinez:2025ahf,Guo:2025muf,Karpie:2023nyg,Adamiak:2023yhz,Zhou:2022wzm,Gurjar:2022jkx,Xu:2022yxb,Chakrabarti:2023djs,Cocuzza:2025qvf}. However, gluon polarization alone cannot account for the complete spin budget, highlighting the importance of quark and gluon OAM~\cite{Leader:2013jra}. Although polarized DIS experiments have provided stringent constraints on the nucleon helicity structure through collinear helicity parton distribution functions (PDFs)~\cite{NNPDF:2017mvq,Borsa:2024mss}, these one-dimensional distributions cannot capture the transverse-momentum and position correlations essential for accessing partonic OAM~\cite{Lorce:2025aqp}. Hard exclusive processes, particularly deeply virtual Compton scattering (DVCS) and deeply virtual meson production (DVMP), have advanced nucleon tomography by constraining GPDs and kinetic OAM through Ji’s sum rule (see the recent review articles on the advancement of GPDs in Refs.~\cite{Guo:2026swz,Liuti:2026jid}). With the upgraded 12 GeV Jefferson Lab programF and the future EIC facilities in the US and China, studies of the nucleon's multidimensional partonic structure will extend across a broad kinematic range, including the sea-quark and gluon sectors~\cite{Dudek:2012vr,Accardi:2012qut,Anderle:2021wcy}. Nevertheless, experimental access to GTMDs remains limited because of the challenging exclusive processes involved and the scarcity of established quantitative factorization frameworks connecting GTMDs to measurable observables~\cite{Ji:2016jgn,Echevarria:2022ztg,Bhattacharya:2017bvs,Echevarria:2016mrc}.

Several processes have been proposed to probe GTMDs and the associated partonic OAM. Diffractive dijet production in $ep$ and $eA$ collisions provides sensitivity primarily to small-$x$ gluon GTMDs, but its phenomenological interpretation and extraction are complicated by soft-gluon radiation and associated backgrounds~\cite{Ji:2016jgn,Hatta:2016aoc,Bhattacharya:2022vvo,Hatta:2016dxp,Mantysaari:2019csc,Boer:2021upt,Manley:2026xot}. Exclusive double Drell--Yan production provides access to quark GTMDs in the Efremov--Radyushkin--Brodsky--Lepage (ERBL) region, but its cross-section is strongly suppressed by the electromagnetic coupling associated with the production of two lepton pairs, making a precise experimental extraction challenging~\cite{Bhattacharya:2017bvs}. These limitations motivate the investigation of alternative exclusive channels that provide experimentally accessible sensitivity to quark and gluon GTMDs and their associated OAM.

Recently, exclusive $\pi^0$ electroproduction has been proposed as a promising probe of quark OAM through the OAM-sensitive GTMD $F_{1,4}$ in the Dokshitzer--Gribov--Lipatov--Altarelli--Parisi (DGLAP) region~\cite{Bhattacharya:2023hbq}. In particular, the azimuthal $\sin 2\phi$ modulation in exclusive $\pi^0$ electroproduction provides sensitivity to the quark OAM encoded in $F_{1,4}$, offering a potentially accessible observable for investigating quark orbital dynamics at future EIC facilities. Moreover, the relevant asymmetry and unpolarized cross-section arise at twist-3, allowing the OAM-sensitive contribution to remain phenomenologically significant. The exclusive coherent diffractive quarkonium production in $ep$ collisions has also been proposed as a complementary avenue for accessing the gluon GTMDs $F_{1,4}$ and $G_{1,1}$~\cite{Bhattacharya:2026qnd,Boer:2023mip}.

In this work, we investigate the $\sin 2\phi$-modulated longitudinal target-spin asymmetry in exclusive $\pi^0$ electroproduction within a quark GTMD framework. We employ a light-front spectator model in which the proton is described as an effective two-body bound state of an active quark and a spectator diquark, with the latter represented by either a scalar or an axial-vector configuration~\cite{Maji:2016yqo}. The corresponding effective light-front wave functions (LFWFs) are constructed within the soft-wall AdS/QCD framework~\cite{Brodsky:2011xx,Gutsche:2013zia,Gutsche:2014yea}. The resulting framework provides a phenomenologically motivated description of the nucleon while retaining explicit information on the quark transverse momentum and orbital structure. The model parameters are fitted by electromagnetic form-factor data, and the framework has subsequently been applied to a broad range of partonic observables, including GPDs~\cite{Maji:2017ill,Chakrabarti:2015ama,Gurjar:2022rcl,Mondal:2015uha}, TMDs~\cite{Maji:2017bcz,Maji:2017zbx,Maji:2017wwd,Gurjar:2021dyv,Maji:2015vsa,Gurjar:2024krn,Gurjar:2023uho, Saha:2026fwe}, Wigner distributions~\cite{Maji:2022tog,Chakrabarti:2017teq,Chakrabarti:2019wjx,Chakrabarti:2016yuw,Gutsche:2016gcd,Maji:2024anj}, and gravitational form factors (GFFs)~\cite{Chakrabarti:2020kdc,Choudhary:2022den,Chakrabarti:2015lba}, yielding phenomenologically consistent descriptions of various observables while incorporating relevant QCD constraints~\cite{Gutsche:2013zia}. Using these LFWFs, we then calculate the relevant $T$-even and $T$-odd contributions to the quark GTMDs and determine their contribution to the OAM-sensitive $\sin 2\phi$ asymmetry. We present numerical predictions for the asymmetry and corresponding unpolarized cross-section at EIC and EicC kinematics, thereby establishing a connection between the multidimensional partonic structure encoded in GTMDs and experimentally accessible observables. Our results provide a phenomenological assessment of exclusive $\pi^0$ electroproduction as a probe of quark orbital motion and provide predictions that can be tested at future EIC and EicC facilities.

The rest of the paper is organized as follows: Section~\ref{sec:LFQDM} introduces the light-front spectator model, the corresponding LFWFs, and their parametrization. Section~\ref{sec:GTMDs} presents the quark GTMD correlators, their parametrization in terms of the GTMDs, and their LFWF overlap representation. In Sec.~\ref{sec:pi0production}, we discuss the kinematics of exclusive $\pi^0$ electroproduction and the Compton form factors, which are expressed as convolutions of transverse-momentum moments of GTMDs with the corresponding hard-scattering coefficients, and present the resulting cross-section parametrization. Section~\ref{sec:results} presents our numerical results for the azimuthal spin asymmetry and unpolarized cross-section and discusses their phenomenological implications. Finally, Sec.~\ref{sec:conclusion} summarizes our conclusions and outlines possible directions for future studies.

\section{LIGHT-FRONT QUARK-DIQUARK MODEL}\label{sec:LFQDM}

In the light-front quark--diquark model (LFQDM) proposed in Refs.~\cite{Gutsche:2013zia, Mondal:2015uha, Maji:2016yqo}, the proton is described as a bound state of an active quark and a spectator diquark. Consistent with the SU$(4)$ spin-flavor structure, the proton state is written as a superposition of an isoscalar-scalar, an isoscalar--axial-vector, and an isovector--axial-vector diquark configuration,
\begin{equation}
|P;\pm\rangle 
= C_S\, |u S^0\rangle^\pm 
+ C_V\, |u A^0\rangle^\pm 
+ C_{VV}\, |d A^1\rangle^\pm .
\label{eg:proton-state}
\end{equation}
where $S$ and $A$ denote the scalar and axial-vector diquark configurations, with the superscript specifying their isospin. The coefficients $C_S$, $C_V$, and $C_{VV}$, with numerical 
values $C_S^2 = 1.3872$, $C_V^2 = 0.6128$, and $C_{VV}^2 = 1$, 
correspond to the isoscalar-scalar diquark singlet state 
$|u S^0\rangle^\pm$, the isoscalar-axial-vector diquark state 
$|u A^0\rangle^\pm$, and the isovector-axial-vector diquark 
state $|d A^1\rangle^\pm$, respectively. Under exchange of $u\leftrightarrow d$ (isospin symmetry), one can define the neutron state.
 We use the light-front coordinates $x^{\pm}=x^{0}\pm x^{3}$ and work in a frame in which the proton has zero transverse momentum, $P=\big(P^{+}, M^2/P^{+}, \mathbf{0}_{\perp}\big)$. The momenta of the struck quark and the spectator diquark are then
\begin{equation}
p=\left(xP^{+}, \frac{\mathbf{p}_{\perp}^{2}+m_q^{2}}{xP^{+}}, \mathbf{p}_{\perp}\right),
\qquad
P_X=\left((1-x)P^{+}, \frac{\mathbf{p}_{\perp}^{2}+m_D^{2}}{(1-x)P^{+}}, -\mathbf{p}_{\perp}\right),
\label{eq:kinematics}
\end{equation}
where $x=p^{+}/P^{+}$ is the longitudinal momentum fraction carried by the struck quark. For the scalar diquark, the two-particle Fock-state expansion with $J^{z}=\pm\tfrac{1}{2}$ reads

\begin{equation}
\lvert u S^0 \rangle^\pm
= \int \frac{{\rm d}x\,{\rm d}^2\mathbf{p}_{\perp}}{2(2\pi)^3\sqrt{x(1-x)}}\,
\Big[
\psi^{\pm(u)}_{+}(x,\mathbf{p}_{\perp})\,\lvert +\tfrac{1}{2},s;xP^+,\mathbf{p}_{\perp}\rangle
+\psi^{\pm(u)}_{-}(x,\mathbf{p}_{\perp})\,\lvert -\tfrac{1}{2},s;xP^+,\mathbf{p}_{\perp}\rangle
\Big].
\label{eq:scalar part fock state}
\end{equation}
where $\lvert \lambda_q, \lambda_s; xP^+, \mathbf{p}_\perp \rangle$ represents a two-particle state composed of a struck quark with helicity $\lambda_q=\pm 1/2$ and a scalar diquark with helicity $\lambda_s=s$. Here, $s$ denotes the helicity of the spin-$0$ singlet diquark, distinguishing it from the spin-$1$ triplet diquark. 
The corresponding state involving a spin-$1$ diquark is given by
\begin{equation}
\begin{split}
\lvert \nu A \rangle^\pm
= \int \frac{{\rm d}x\,{\rm d}^2\mathbf{p}_{\perp}}{2(2\pi)^3\sqrt{x(1-x)}}\,
\Big[ 
&\psi^{\pm(\nu)}_{++}(x,\mathbf{p}_{\perp})\,\lvert +\tfrac{1}{2},+1;xP^+,\mathbf{p}_{\perp}\rangle
+ \psi^{\pm(\nu)}_{-+}(x,\mathbf{p}_{\perp})\,\lvert -\tfrac{1}{2},+1;xP^+,\mathbf{p}_{\perp}\rangle \\
&+ \psi^{\pm(\nu)}_{+0}(x,\mathbf{p}_{\perp})\,\lvert +\tfrac{1}{2},0;xP^+,\mathbf{p}_{\perp}\rangle
+ \psi^{\pm(\nu)}_{-0}(x,\mathbf{p}_{\perp})\,\lvert -\tfrac{1}{2},0;xP^+,\mathbf{p}_{\perp}\rangle \\
&+ \psi^{\pm(\nu)}_{+-}(x,\mathbf{p}_{\perp})\,\lvert +\tfrac{1}{2},-1;xP^+,\mathbf{p}_{\perp}\rangle
+ \psi^{\pm(\nu)}_{--}(x,\mathbf{p}_{\perp})\,\lvert -\tfrac{1}{2},-1;xP^+,\mathbf{p}_{\perp}\rangle
\Big].
\label{eq:Vector_part fock state}
\end{split}
\end{equation}
 where $\lambda_A=+1,0,-1$ runs over the three helicity states of the axial-vector diquark accompanying a quark of flavor $\nu\in\{u,d\}$.

\subsection{Final state interaction}
\begin{figure}[htbp]
    \centering
  \includegraphics[width=0.48\linewidth]{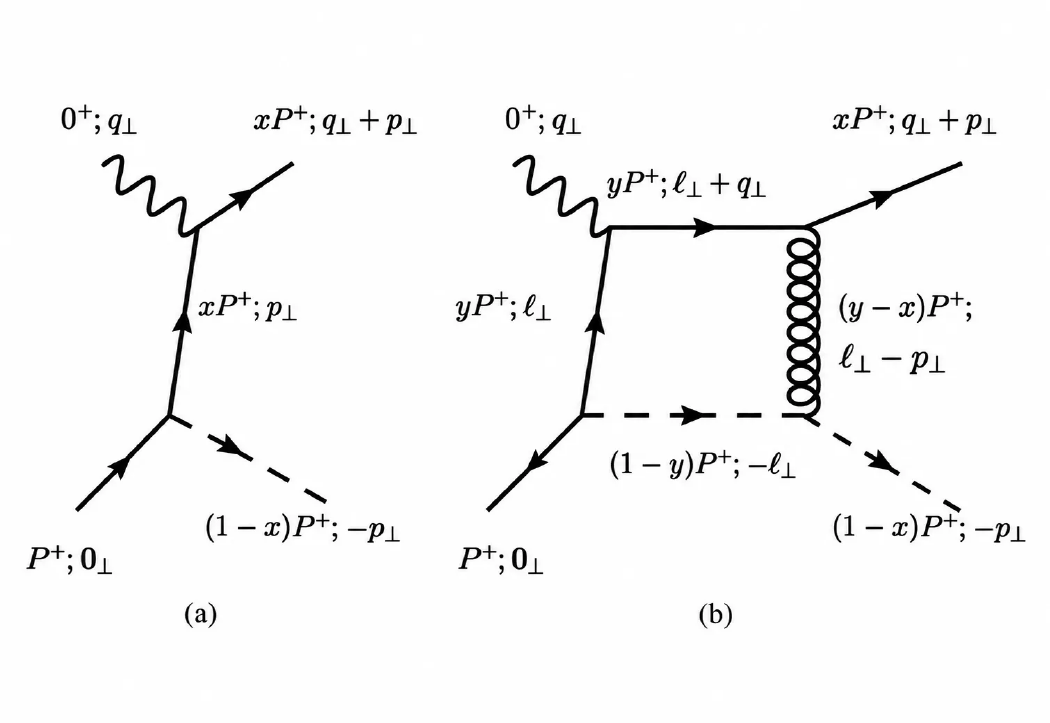}
    \caption{ Diagrams for $\gamma^{*} P \rightarrow q\,(qq)$: tree level (left) and the final-state interaction through one-gluon exchange between the struck quark and the spectator diquark (right).} 
    \label{fig:feynman_diagram}
\end{figure}
 Brodsky, Hwang, and Schmidt demonstrated that the final-state interaction (FSI) between the struck quark and the spectator generates a nontrivial phase in the scattering amplitude, which gives rise to the Sivers and Boer--Mulders asymmetries~\cite{Brodsky:2002cx}. In the present model, the effect of the FSI is incorporated through a spin-dependent complex phase in the LFWFs. The kinematics of the process $\gamma^* P \rightarrow q(qq)$ for the tree-level and final-state interaction diagrams are shown in Fig.~\ref{fig:feynman_diagram}. This phase gives rise to Fth non-vanishing $T$-odd distributions~\cite{Maji:2017wwd, Chakrabarti:2019wjx} and the corresponding modified LFWFs are given as follows:\\
 (a) for scalar diquark
\begin{equation}
\begin{aligned}
\psi_{+}^{+(u)}(x,\mathbf{p}_{\perp})
&= N_S \left[1+i\frac{e_1e_2}{8\pi}
\left(\mathbf{p}_{\perp}^{2}+B\right)g_1\right]
\varphi_1^{(u)}(x,\mathbf{p}_{\perp}),\\
\psi_{-}^{+(u)}(x,\mathbf{p}_{\perp})
&= N_S\left(-\frac{p^1+i p^2}{xM}\right)
\left[1+i\frac{e_1e_2}{8\pi}
\left(\mathbf{p}_{\perp}^{2}+B\right)g_2\right]
\varphi_2^{(u)}(x,\mathbf{p}_{\perp}),\\
\psi_{+}^{-(u)}(x,\mathbf{p}_{\perp})
&= N_S\left(\frac{p^1-i p^2}{xM}\right)
\left[1+i\frac{e_1e_2}{8\pi}
\left(\mathbf{p}_{\perp}^{2}+B\right)g_2\right]
\varphi_2^{(u)}(x,\mathbf{p}_{\perp}),\\
\psi_{-}^{-(u)}(x,\mathbf{p}_{\perp})
&= N_S \left[1+i\frac{e_1e_2}{8\pi}
\left(\mathbf{p}_{\perp}^{2}+B\right)g_1\right]
\varphi_1^{(u)}(x,\mathbf{p}_{\perp}).
\end{aligned}
\label{eq:Scalar_part_wavefunction}
\end{equation}
(b) for axial-vector diquark ( $J = +\tfrac{1}{2}$)
\begin{equation}
\begin{aligned}
\psi_{++}^{+(\nu)}(x,\mathbf{p}_{\perp})
&=N_1^{(\nu)}\sqrt{\frac{2}{3}}
\left(\frac{p^1-i p^2}{xM}\right)
\left[1+i\frac{e_1e_2}{8\pi}
\left(\mathbf{p}_{\perp}^{2}+B\right)g_2\right]
\varphi_2^{(\nu)}(x,\mathbf{p}_{\perp}),\\
\psi_{-+}^{+(\nu)}(x,\mathbf{p}_{\perp})
&=N_1^{(\nu)}\sqrt{\frac{2}{3}}
\left[1+i\frac{e_1e_2}{8\pi}
\left(\mathbf{p}_{\perp}^{2}+B\right)g_1\right]
\varphi_1^{(\nu)}(x,\mathbf{p}_{\perp}),\\
\psi_{+0}^{+(\nu)}(x,\mathbf{p}_{\perp})
&=-N_0^{(\nu)}\sqrt{\frac{1}{3}}
\left[1+i\frac{e_1e_2}{8\pi}
\left(\mathbf{p}_{\perp}^{2}+B\right)g_1\right]
\varphi_1^{(\nu)}(x,\mathbf{p}_{\perp}),\\
\psi_{-0}^{+(\nu)}(x,\mathbf{p}_{\perp})
&=N_0^{(\nu)}\sqrt{\frac{1}{3}}
\left(\frac{p^1+i p^2}{xM}\right)
\left[1+i\frac{e_1e_2}{8\pi}
\left(\mathbf{p}_{\perp}^{2}+B\right)g_2\right]
\varphi_2^{(\nu)}(x,\mathbf{p}_{\perp}),\\
\psi_{+-}^{+(\nu)}(x,\mathbf{p}_{\perp})
&=0,\\
\psi_{--}^{+(\nu)}(x,\mathbf{p}_{\perp})
&=0.
\end{aligned}
\label{eq: vector wavefunction for up}
\end{equation}

and for $J = -\tfrac{1}{2}$

\begin{equation}
\begin{aligned}
\psi_{++}^{-(\nu)}(x,\mathbf{p}_{\perp})
&=0,\\
\psi_{-+}^{-(\nu)}(x,\mathbf{p}_{\perp})
&=0,\\
\psi_{+0}^{-(\nu)}(x,\mathbf{p}_{\perp})
&=N_0^{(\nu)}\sqrt{\frac{1}{3}}
\left(\frac{p^1-i p^2}{xM}\right)
\left[1+i\frac{e_1e_2}{8\pi}
\left(\mathbf{p}_{\perp}^{2}+B\right)g_2\right]
\varphi_2^{(\nu)}(x,\mathbf{p}_{\perp}),\\
\psi_{-0}^{-(\nu)}(x,\mathbf{p}_{\perp})
&=N_0^{(\nu)}\sqrt{\frac{1}{3}}
\left[1+i\frac{e_1e_2}{8\pi}
\left(\mathbf{p}_{\perp}^{2}+B\right)g_1\right]
\varphi_1^{(\nu)}(x,\mathbf{p}_{\perp}),\\
\psi_{+-}^{-(\nu)}(x,\mathbf{p}_{\perp})
&=-N_1^{(\nu)}\sqrt{\frac{2}{3}}
\left[1+i\frac{e_1e_2}{8\pi}
\left(\mathbf{p}_{\perp}^{2}+B\right)g_1\right]
\varphi_1^{(\nu)}(x,\mathbf{p}_{\perp}),\\
\psi_{--}^{-(\nu)}(x,\mathbf{p}_{\perp})
&=N_1^{(\nu)}\sqrt{\frac{2}{3}}
\left(\frac{p^1+i p^2}{xM}\right)
\left[1+i\frac{e_1e_2}{8\pi}
\left(\mathbf{p}_{\perp}^{2}+B\right)g_2\right]
\varphi_2^{(\nu)}(x,\mathbf{p}_{\perp}).
\end{aligned}
\label{eq: vector wavefunction for down}
\end{equation}
where $g_{1,2}$ are the FSI functions
\begin{equation}
g_1
=\int_0^1 {\rm d}\alpha\,
\frac{-1}
{\alpha(1-\alpha)\mathbf{p}_{\perp}^{2}
+\alpha m_g^2
+(1-\alpha)B},
\label{eq:g1}
\end{equation}

\begin{equation}
g_2
=\int_0^1 {\rm d}\alpha\,
\frac{-\alpha}
{\alpha(1-\alpha)\mathbf{p}_{\perp}^{2}
+\alpha m_g^2
+(1-\alpha)B},
\label{eq:g2}
\end{equation}
and 
\begin{equation}
B
=x(1-x)
\left(
-M^2+\frac{m_q^2}{x}
+\frac{m_D^2}{1-x}
\right).
\label{eq:B}
\end{equation}
where $M$, $m_q$, $m_D$, and $m_g$ are the masses of the proton, the struck quark, the spectator diquark, and the exchanged gluon, respectively. The FSI functions, $g_{1}$ and $g_{2}$ are obtained by evaluating the loop integrals in Eqs.~\eqref{eq:g1} and \eqref{eq:g2}, retaining only terms linear in the FSI phase and neglecting higher-order contributions when evaluating the overlap products. The FSI is mediated by one-gluon exchange, where $e_1$ and $e_2$ denote the color charges of the struck quark and the spectator diquark, respectively. The gluon mass $m_g$ serves as an infrared regulator, and the limit $m_g \to 0$ is taken only after combining the phase contributions in the overlap representation of the LFWFs. In the absence of the FSI (i.e., $e_1e_2\to 0$),  
Eqs.~\eqref{eq:Scalar_part_wavefunction}--\eqref{eq: vector wavefunction for down} reduce to the tree-level LFWFs. 

The normalization constants $N_S$, $N_{0}^{(\nu)}$, and $N_{1}^{(\nu)}$ are listed in Table~\ref{tab:Normalizationconstant}. The LFWFs  $\varphi_{i}^{(\nu)}(x,\mathbf{p}_{\perp})$, are taken in a modified form of the soft-wall AdS/QCD wave functions and are expressed as follows:
\begin{equation}
\varphi^{(\nu)}_i(x,\mathbf{p}_\perp)
=
\frac{4\pi}{\kappa} \,\sqrt{\frac{\log(1/x)}{(1-x)}}
\,x^{a_i^{\nu}} (1-x)^{b_i^{\nu}}
\exp\!\left[
-\delta^{\nu}\,\frac{\mathbf{p}_\perp^{\,2}}
{2\kappa^{2}}
\frac{\log(1/x)}{(1-x)^{2}}
\right],
\qquad (i=1,2).
\label{eq: Ads/ACD wavefunction}
\end{equation}
 which reduce to the AdS/QCD prediction~\cite{Brodsky2008, deTeramond:2011aml} for $a_{i}^{\nu}=b_{i}^{\nu}=0$ and $\delta^{\nu}=1$. We use the AdS/QCD scale parameter $\kappa=0.4~\mathrm{GeV}$~\cite{Chakrabarti:2013dda, Chakrabarti:2013gra}, the proton mass $M=0.938~\mathrm{GeV}$, the diquark mass $m_D=0.894~\mathrm{GeV}$, and the quark, $m_q=0.055 ~\mathrm{GeV}$~\cite{Chakrabarti:2019wjx}. The parameters $a_i^{\nu}$, $b_i^{\nu}$, and $\delta^{\nu}$ are determined at the initial scale $\mu_0=0.313~\mathrm{GeV}$~\cite{Maji:2016yqo} and are listed in Table~\ref{tab:fitted_parameters}.

\begin{table}[h]
\centering
\renewcommand{\arraystretch}{1.5} 
\setlength{\tabcolsep}{12pt}       
\caption{Values of normalization constants $N_i$ corresponding to both u and d quarks.}
\label{tab:Normalizationconstant}
\begin{tabular}{c c c c}
\hline
$\nu$ & $N_{S}^{(\nu)}$ & $N_0^{(\nu)}$ & $N_1^{(\nu)}$ \\
\hline
$u$ & 2.0191 & 3.2050 & 0.9895 \\
$d$ & 0      & 5.9423 & 1.1616 \\
\hline
\end{tabular}
\end{table}

\begin{table}[ht]
\centering
\caption{The fitted parameters for $u$ and $d$ quarks.}
\label{tab:fitted_parameters}
\begin{ruledtabular}
\begin{tabular}{c c c c c c}
$\nu$ 
& $a_1^{\nu}$ 
& $b_1^{\nu}$ 
& $a_2^{\nu}$ 
& $b_2^{\nu}$ 
& $\delta^{\nu}$ \\
\hline
$u$ 
& $0.280 \pm 0.001$ 
& $0.1716 \pm 0.0051$ 
& $0.84 \pm 0.02$ 
& $0.2284 \pm 0.0035$ 
& $1.0$ \\

$d$ 
& $0.5850 \pm 0.0003$ 
& $0.7000 \pm 0.0002$ 
& $0.9434^{+0.0017}_{-0.0013}$ 
& $0.64^{+0.0082}_{-0.0022}$ 
& $1.0$ \\
\end{tabular}
\end{ruledtabular}
\end{table}

\section{Quark GTMDS WITH NONZERO SKEWNESS IN LFQDM}\label{sec:GTMDs}
In this section, we compute the leading-twist quark GTMDs at nonzero skewness in the LFQDM introduced in Sec.~\ref{sec:LFQDM}, keeping both the $T$-even and the $T$-odd parts. The GTMDs contain more information than either TMDs or GPDs alone. In particular, they give access to the quark OAM and to spin--orbit correlations, which is our main interest in this work. The quark--quark GTMD correlator is obtained by integrating the generalized parton correlation functions (GPCFs) over the light-front energy $k^-$, evaluated at equal light-front time $z^+=0$~\cite{Meissner:2009ww},

\begin{equation}
W^{[\Gamma]}_{\left[\lambda''\lambda'\right]}
(x,\xi,\boldsymbol{\Delta}_{\perp},\mathbf{p}_{\perp})
=
\frac{1}{2}
\int 
\frac{{\rm d}z^-{\rm d}^2\mathbf{z}_{\perp}}{2(2\pi)^3}
e^{ip\cdot z}
\left\langle P'';\lambda''\left|
\bar{\psi}\left(-\frac{z}{2}\right)
\Gamma
\mathcal{W}_{[-z/2,z/2]}
\psi\left(\frac{z}{2}\right)
\right|P';\lambda'\right\rangle
\bigg|_{z^+=0}.
\label{eq:GTMD_correlator}
\end{equation}
where $\big| P';\lambda'\rangle$ and $\big| P'';\lambda''\rangle$ are the initial and final proton states with helicities $\lambda'$ and $\lambda''$. The $\Gamma$ indicates the leading-twist Dirac bilinear; specifically, $\Gamma \in\{\gamma^+, \gamma^+\gamma_5\}$ corresponds to unpolarized and longitudinally polarized quarks, respectively. The Wilson line $\mathcal{W}_{[-z/2, z/2]}$ guarantees SU(3) color gauge invariance for the bilocal quark field operators. {In the present calculation, we consider a future-pointing staple-shaped Wilson line, appropriate for processes involving FSIs. Within the spectator-diquark model, its effects are approximated by a one-gluon exchange between the struck quark and the spectator diquark, generating the spin-dependent phases in the LFWFs given in Eqs.~\eqref{eq:Scalar_part_wavefunction}–\eqref{eq: vector wavefunction for down}. Therefore, the resulting GTMD \(F_{1,4}\) is associated with the canonical quark OAM in the Jaffe–Manohar decomposition, in contrast to the kinetic OAM in the Ji decomposition, which corresponds to a straight Wilson line.}

We work in the symmetric frame, with average proton momentum $P=(P'+P'')/2$ and momentum transfer $\Delta=P''-P'$. In light-front components $(x^+,x^-,\mathbf{x}_\perp)$, with $x^{\pm}=x^0\pm x^3$, these are
\begin{equation}
P \equiv
\left(
P^+,
\frac{M^2+\mathbf{\Delta}_\perp^2/4}{(1-\xi^2)P^+},
\mathbf{0}_\perp
\right),\qquad
\Delta \equiv
\left(
-2\xi P^+,
\frac{2\xi(M^2+\mathbf{\Delta}_\perp^2/4)}{(1-\xi^2) P^+},
\boldsymbol{\Delta}_\perp
\right).
\end{equation}
where $\xi=-\Delta^+/(2P^+)$ is the skewness parameter. The struck quark momentum is $p=(xP^+,\,p^-,\,\mathbf{p}_\perp)$. The incoming and outgoing proton momenta are then
\begin{align}
P' &=\left((1+\xi)P^+,\ \frac{M^2+\boldsymbol{\Delta}_\perp^2/4}{(1+\xi)P^+},\ -\frac{\boldsymbol{\Delta}_\perp}{2}\right),
\label{eq:initial_momentum_of_P}\\
P'' &=\left((1-\xi)P^+,\ \frac{M^2+\boldsymbol{\Delta}_\perp^2/4}{(1-\xi)P^+},\ \frac{\boldsymbol{\Delta}_\perp}{2}\right),
\label{eq:finial_momentum_of_P}
\end{align}
and the squared momentum transfer is
\begin{equation}
t=\Delta^2=-\frac{4\xi^2M^2+\boldsymbol{\Delta}_\perp^2}{1-\xi^2}.
\label{eq:transverse_momentum_square}
\end{equation}

The initial and final transverse momentum of the struck quark, together with the longitudinal momentum fraction in the DGLAP region $\xi < x \leq 1$, are given by

\begin{equation}
\mathbf{p}'_{\perp}
=
\mathbf{p}_{\perp}
-
(1-x')\frac{\boldsymbol{\Delta}_{\perp}}{2},
\qquad
\text{with}
\qquad
x'=\frac{x+\xi}{1+\xi},
\end{equation}
\begin{equation}
\mathbf{p}''_{\perp}
=
\mathbf{p}_{\perp}
+
(1-x'')\frac{\boldsymbol{\Delta}_{\perp}}{2},
\qquad
\text{with}
\qquad
x''=\frac{x-\xi}{1-\xi}\,.
\end{equation}

Following Ref.~\cite{Meissner:2009ww}, we parametrize the unpolarized and longitudinally polarized quark--quark GTMD correlator~\eqref{eq:GTMD_correlator} for $\Gamma \in \{ \gamma^+, \gamma^+\gamma_5\}$  as

\begin{equation}
W_{\lambda'',\lambda'}^{[\gamma^+]}
=
\frac{1}{2M}\,
\bar{u}(P'',\lambda'')
\left[
F_{1,1}
+\frac{i\sigma^{i+}}{P^+}
\left(
p_\perp^i F_{1,2}
+\Delta_\perp^i F_{1,3}
\right)
+\frac{i\sigma^{ij}p_\perp^i\Delta_\perp^j}{M^2}
F_{1,4}
\right]
u(P',\lambda'),
\label{eq:F_type_parameterization}
\end{equation}
and
\begin{equation} 
W_{\lambda'',\lambda'}^{[\gamma^+\gamma_5]}
=
\frac{1}{2M}\,
\bar{u}(P'',\lambda'')
\left[
-\frac{i\epsilon_\perp^{ij}p_\perp^i\Delta_\perp^j}{M^2}
G_{1,1}
+\frac{i\sigma^{i+}\gamma_5 p_\perp^i}{P^+}
G_{1,2}
+\frac{i\sigma^{i+}\gamma_5\Delta_\perp^i}{P^+}
G_{1,3}
+i\sigma^{+-}\gamma_5 G_{1,4}
\right]
u(P',\lambda').
\label{eq:G_type_parameterization}
\end{equation}
respectively. Here $\epsilon^{ij}_{\perp}$ denotes the transverse components of the Levi-Civita tensor, with the convention $\epsilon^{12}_{\perp}=1$. $\bar{u}(P'',\lambda'')$ and $u(P',\lambda')$ represent the outgoing (incoming) light-front Dirac spinors with momentum $P''(P')$ and helicity $\lambda'' (\lambda')$, as specified in Appendix~\ref{eq:Light-front spinor} with further detailed discussion. Each GTMD depends on $(x,\xi,\mathbf{p}_{\perp},\mathbf{\Delta}_{\perp},
\mathbf{p}_{\perp}\cdot\mathbf{\Delta}_{\perp})$; for notational convenience, these arguments are suppressed in the expression above.  Moreover, the GTMDs are complex, $X=X^{e}+iX^{o}$, and their real and imaginary parts are the $T$-even and $T$-odd GTMDs, respectively~\cite{Meissner:2009ww}.

The overlap representation of the quark--quark GTMD correlator in Eq.~\eqref{eq:GTMD_correlator} in terms of LFWFs for the unpolarized case $(\Gamma=\gamma^+)$ and the longitudinally polarized case $(\Gamma=\gamma^+\gamma_5)$ is given by\\

(a) For scalar diquark

\begin{align}
W^{[\gamma^+](S)}_{[\lambda''\lambda']}
&=\frac{1}{16\pi^3}\sum_{\lambda_q}
\psi^{\lambda''*}_{\lambda_q}(x'',\mathbf{p}''_\perp)\,
\psi^{\lambda'}_{\lambda_q}(x',\mathbf{p}'_\perp),
\label{eq:Overalaped for unpolarized S}\\
W^{[\gamma^+\gamma_5](S)}_{[\lambda''\lambda']}
&=\frac{1}{16\pi^3}\sum_{\lambda_q}(2\lambda_q)\,
\psi^{\lambda''*}_{\lambda_q}(x'',\mathbf{p}''_\perp)\,
\psi^{\lambda'}_{\lambda_q}(x',\mathbf{p}'_\perp)\,.
\label{eq:Overalaped for longitidinal S}
\end{align}
(b) for axial-vector diquark
\begin{align}
W^{[\gamma^+](A)}_{[\lambda''\lambda']}
&=\frac{1}{16\pi^3}\sum_{\lambda_q}\sum_{\lambda_D}
\psi^{\lambda''*}_{\lambda_q\lambda_D}(x'',\mathbf{p}''_\perp)\,
\psi^{\lambda'}_{\lambda_q\lambda_D}(x',\mathbf{p}'_\perp),
\label{eq:Overalaped for unpolarized A}\\
W^{[\gamma^+\gamma_5](A)}_{[\lambda''\lambda']}
&=\frac{1}{16\pi^3}\sum_{\lambda_q}\sum_{\lambda_D}(2\lambda_q)\,
\psi^{\lambda''*}_{\lambda_q\lambda_D}(x'',\mathbf{p}''_\perp)\,
\psi^{\lambda'}_{\lambda_q\lambda_D}(x',\mathbf{p}'_\perp).
\label{eq:Overalaped for longitidinal A}
\end{align}

The correlator for a quark of flavor $\nu$ is then expressed in terms of scalar and axial-vector diquark states as 
\begin{equation}
W^{\nu[\Gamma]}_{[\lambda''\lambda']}
=C_S^2\,W^{[\Gamma](S)}_{[\lambda''\lambda']}
+C_A^2\,W^{[\Gamma](A)}_{[\lambda''\lambda']}\,.
\label{eq:flavor_decomposition}
\end{equation}
with the coefficient $C_A=C_V$ for the $u$ quark and $C_A=C_{VV}$ for the $d$ quark.
\subsection{\texorpdfstring{$T$}{T}-even and \texorpdfstring{$T$}{T}-odd GTMDs}

 By inserting the LFWFs into Eqs.~\eqref{eq:Overalaped for unpolarized S}--\eqref{eq:flavor_decomposition} and comparing them with the parametrizations~\eqref{eq:F_type_parameterization} and \eqref{eq:G_type_parameterization} for each combination of proton helicities. We obtain all the $F$- and $G$-type GTMDs in closed form as follows:\\

(i) unpolarized $(\Gamma=\gamma^+)$ $T$-even GTMDs :

\begin{equation}
\begin{aligned}
F^{(e)\nu}_{1,1}\left(x,\xi,\mathbf{p}_{\perp},\mathbf{\Delta}_{\perp},
\mathbf{p}_{\perp}\cdot\mathbf{\Delta}_{\perp}\right)
={}&N_{F11}^{\nu}\frac{1}{16\pi^{3}}\sqrt{1-\xi^{2}}
\Bigg[
A_{1}^{\nu}(x'')A_{1}^{\nu}(x')
\\
&\quad+
\left\{
\mathbf{p}_{\perp}^{2}
-\frac{\mathbf{\Delta}_\perp^2}{4}
\frac{(1-x)^{2}}{1-\xi^{2}}
+\frac{\xi(1-x)}{1-\xi^{2}}
\left(\mathbf{p}_{\perp}\!\cdot\!\mathbf{\Delta}_{\perp}\right)
\right\}
\\
&\quad\times
\frac{A_{2}^{\nu}(x'')A_{2}^{\nu}(x')}
{x''x'M^{2}}
\Bigg]
\exp\left[-\tilde{a}(x'')\mathbf{p''}_{\perp}^{\,2}
-\tilde{a}(x')\mathbf{p'}_{\perp}^{2}\right],
\label{Eq:T-even_F11}
\end{aligned}
\end{equation}

\begin{equation}
\begin{aligned}
F_{1,2}^{(e)\nu}\left(x,\xi,\mathbf{p}_{\perp},\mathbf{\Delta}_{\perp},
\mathbf{p}_{\perp}\cdot\mathbf{\Delta}_{\perp}\right)
={}&-N_{F12}^{\nu}\frac{1}{16\pi^{3}}
\frac{1}{\sqrt{1-\xi^{2}}}
\left[
\frac{A_{1}^{\nu}(x'')A_{2}^{\nu}(x')}{x'}
-\frac{A_{2}^{\nu}(x'')A_{1}^{\nu}(x')}{x''}
\right]
\\
&\quad\times
\exp\left[
-\tilde{a}(x'')\mathbf{p''}_{\perp}^{2}
-\tilde{a}(x')\mathbf{p'}_{\perp}^{2}
\right]
-\frac{\mathbf{\Delta}_\perp^2}{2M^{2}}
\frac{\xi}{1-\xi^{2}}
F_{1,4}^{(e)\nu}\,,
\label{Eq:T-even_F12}
\end{aligned}
\end{equation}

\begin{equation}
\begin{aligned}
F_{1,4}^{(e)\nu}\left(x,\xi,\mathbf{p}_{\perp},\mathbf{\Delta}_{\perp},
\mathbf{p}_{\perp}\cdot\mathbf{\Delta}_{\perp}\right)
={}&-N_{F14}^{\nu}\frac{1}{16\pi^{3}}
\frac{1}{\sqrt{1-\xi^{2}}}
\frac{(1-x)}{x''x'}
A_{2}^{\nu}(x'')A_{2}^{\nu}(x')
\exp\left[
-\tilde{a}(x'')\mathbf{p''}_{\perp}^{2}
-\tilde{a}(x')\mathbf{p'}_{\perp}^{2}
\right].
\label{Eq:T-even_F14}
\end{aligned}
\end{equation}

(ii) unpolarized $(\Gamma=\gamma^+)$ $T$-odd GTMDs:

\begin{equation}
\begin{aligned}
F_{1,1}^{(o)\nu}
\left(x,\xi,\mathbf{p}_{\perp},\mathbf{\Delta}_{\perp},
\mathbf{p}_{\perp}\cdot\mathbf{\Delta}_{\perp}\right)
={}&
N_{F11}^{\nu}\frac{1}{16\pi^3}\sqrt{1-\xi^2}
\Bigg[
(\chi_1'-\chi_1'')
A_1^\nu(x'')A_1^\nu(x')
\\
&+
\Bigg\{
\mathbf{p}_\perp^2
-\frac{\mathbf{\Delta}_\perp^2}{4}
\frac{(1-x)^2}{1-\xi^2}
+\frac{\xi(1-x)}{1-\xi^2}
(\mathbf{p}_\perp\cdot\mathbf{\Delta}_\perp)
\Bigg\}
(\chi_2'-\chi_2'')
\frac{A_2^\nu(x'')A_2^\nu(x')}
{x''x'M^2}
\Bigg]
\\
&\qquad\times
\exp\Big[
-\tilde{a}(x'')\mathbf{p}_\perp^{\prime\prime 2}
-\tilde{a}(x')\mathbf{p}_\perp^{\prime 2}
\Big],
\label{Eq:T-odd_F11}
\end{aligned}
\end{equation}

\begin{equation}
\begin{aligned}
F_{1,2}^{(o)\nu}
\left(x,\xi,\mathbf{p}_{\perp},\mathbf{\Delta}_{\perp},
\mathbf{p}_{\perp}\cdot\mathbf{\Delta}_{\perp}\right)
={}&
\frac{1}{16\pi^3}
\Bigg[
N_{F12}^{\nu}\frac{1}{\sqrt{1-\xi^2}}
\Bigg\{
(\chi_1''-\chi_2')
\frac{A_1^\nu(x'')A_2^\nu(x')}{x'}
-(\chi_2''-\chi_1')
\frac{A_2^\nu(x'')A_1^\nu(x')}{x''}
\Bigg\}
\\
&\qquad
-\frac{\mathbf{\Delta}_\perp^2}{2M^2}
N_{F14}^{\nu}
\frac{\xi}{(1-\xi^2)^{3/2}}
\frac{(1-x)}{x''x'}
(\chi_2''-\chi_2')
A_2^\nu(x'')A_2^\nu(x')
\Bigg]
\\
&\qquad\times
\exp\Big[
-\tilde{a}(x'')\mathbf{p}_\perp^{\prime\prime 2}
-\tilde{a}(x')\mathbf{p}_\perp^{\prime 2}
\Big],
\label{Eq:T-odd_F12}
\end{aligned}
\end{equation}

\begin{equation}
\begin{aligned}
F_{1,4}^{(o)\nu}
\left(x,\xi,\mathbf{p}_{\perp},\mathbf{\Delta}_{\perp},
\mathbf{p}_{\perp}\cdot\mathbf{\Delta}_{\perp}\right)
={}&
-N_{F14}^{\nu}\frac{1}{16\pi^3}
\frac{(1-x)}{\sqrt{1-\xi^2}}
\frac{1}{x''x'}
(\chi_2'-\chi_2'')
A_2^\nu(x'')A_2^\nu(x')
\exp\Big[
-\tilde{a}(x'')\mathbf{p}_\perp^{\prime\prime 2}
-\tilde{a}(x')\mathbf{p}_\perp^{\prime 2}
\Big].
\label{eq:Eq:T-odd_F14}
\end{aligned}
\end{equation}

(iii) longitudinally polarized quark $(\Gamma=\gamma^+\gamma_5)$ $T$-even:

\begin{equation}
\begin{aligned}
G_{1,1}^{(e)\nu}\left(x,\xi,\mathbf{p}_{\perp},\mathbf{\Delta}_{\perp},
\mathbf{p}_{\perp}\cdot\mathbf{\Delta}_{\perp}\right)
={}&-N_{G11}^{\nu}\frac{1}{16\pi^{3}}
\frac{(1-x)}{\sqrt{1-\xi^{2}}}
\frac{1}{x''x'}
A_{2}^{\nu}(x'')A_{2}^{\nu}(x')
\exp\left[
-\tilde{a}(x'')\mathbf{p''}_{\perp}^{2}
-\tilde{a}(x')\mathbf{p'}_{\perp}^{2}
\right],
\label{eq:Eq:T-even_G11}
\end{aligned}
\end{equation}

\begin{equation}
\begin{aligned}
G_{1,2}^{(e)\nu}\left(x,\xi,\mathbf{p}_{\perp},\mathbf{\Delta}_{\perp},
\mathbf{p}_{\perp}\cdot\mathbf{\Delta}_{\perp}\right)
={}&N_{G12}^{\nu}\frac{1}{16\pi^{3}}
\frac{1}{\sqrt{1-\xi^{2}}}
\left[
\frac{A_{1}^{\nu}(x'')A_{2}^{\nu}(x')}{x'}
+
\frac{A_{2}^{\nu}(x'')A_{1}^{\nu}(x')}{x''}
\right]
\\
&\quad\times
\exp\left[
-\tilde{a}(x'')\mathbf{p''}_{\perp}^{2}
-\tilde{a}(x')\mathbf{p'}_{\perp}^{2}
\right] +\frac{\mathbf{\Delta}_{\perp}^2}{2M^2(1-\xi^2)}G_{1,1}^{(e)\nu},
\label{eq:T-even_G12}
\end{aligned}
\end{equation}

\begin{equation}
\begin{aligned}
G_{1,4}^{(e)\nu}\left(x,\xi,\mathbf{p}_{\perp},\mathbf{\Delta}_{\perp},
\mathbf{p}_{\perp}\cdot\mathbf{\Delta}_{\perp}\right)
={}&N_{G14}^{\nu}\frac{1}{16\pi^{3}}
\sqrt{1-\xi^{2}}
\frac{1}{2}
\Bigg[
A_{1}^{\nu}(x'')A_{1}^{\nu}(x')
-
\left\{
\mathbf{p}_{\perp}^{2}
-\frac{\mathbf{\Delta}_\perp^2}{4}
\frac{(1-x)^{2}}{1-\xi^{2}}
+\frac{\xi(1-x)}{1-\xi^{2}}
\left(\mathbf{p}_{\perp}\!\cdot\!\mathbf{\Delta}_{\perp}\right)
\right\}
\\
&\quad\times
\frac{A_{2}^{\nu}(x'')A_{2}^{\nu}(x')}
{x''x'M^{2}}
\Bigg]
\exp\left[
-\tilde{a}(x'')\mathbf{p''}_{\perp}^{2}
-\tilde{a}(x')\mathbf{p'}_{\perp}^{2}
\right]\,.
\label{eq:T-even_G14}
\end{aligned}
\end{equation}

(iv) longitudinally polarized quark $(\Gamma=\gamma^+\gamma_5)$ $T$-odd:

\begin{equation}
\begin{aligned}
G_{1,1}^{(o)\nu}
\left(x,\xi,\mathbf{p}_{\perp},\mathbf{\Delta}_{\perp},
\mathbf{p}_{\perp}\cdot\mathbf{\Delta}_{\perp}\right)
={}&
-N_{G11}^{\nu}\frac{1}{16\pi^3}
\frac{(1-x)}{\sqrt{1-\xi^2}}
\frac{1}{x''x'}(\chi_2'-\chi_2'')
A_2^\nu(x'')A_2^\nu(x')
\\
&\qquad\times
\exp\Big[
-\tilde{a}(x'')\mathbf{p}_\perp^{\prime\prime 2}
-\tilde{a}(x')\mathbf{p}_\perp^{\prime 2}
\Big],
\label{eq:T-odd_G11}
\end{aligned}
\end{equation}

\begin{equation}
\begin{aligned}
G_{1,2}^{(o)\nu}
\left(x,\xi,\mathbf{p}_{\perp},\mathbf{\Delta}_{\perp},
\mathbf{p}_{\perp}\cdot\mathbf{\Delta}_{\perp}\right)
={}&
-N_{G12}^{\nu}\frac{1}{16\pi^3}
\frac{1}{\sqrt{1-\xi^2}}
\Bigg[
(\chi_1''-\chi_2')\frac{A_1^\nu(x'')A_2^\nu(x')}{x'}
+
(\chi_2''-\chi_1')\frac{A_2^\nu(x'')A_1^\nu(x')}{x''}
\Bigg]
\\
&\qquad\times
\exp\Big[
-\tilde{a}(x'')\mathbf{p}_\perp^{\prime\prime 2}
-\tilde{a}(x')\mathbf{p}_\perp^{\prime 2}
\Big] +\frac{\mathbf{\Delta}_{\perp}^2}{2M^2(1-\xi^2)}G_{1,1}^{(o)\nu},
\label{eq:T-odd_G12}
\end{aligned}
\end{equation}

\begin{equation}
\begin{aligned}
G_{1,4}^{(o)\nu}
\left(x,\xi,\mathbf{p}_{\perp},\mathbf{\Delta}_{\perp},
\mathbf{p}_{\perp}\cdot\mathbf{\Delta}_{\perp}\right)
={}&
N_{G14}^{\nu}\frac{1}{16\pi^3}
\sqrt{1-\xi^2}\,\frac{1}{2}
\Bigg[
A_1^\nu(x'')A_1^\nu(x') (\chi_1'-\chi_1'')
\\
&\quad +
\Bigg\{
\mathbf{p}_\perp^2
-\frac{\mathbf{\Delta}_\perp^2}{4}
\frac{(1-x)^2}{1-\xi^2}
+\frac{\xi(1-x)}{1-\xi^2}
(\mathbf{p}_\perp\cdot\mathbf{\Delta}_\perp)
\Bigg\}
(\chi_2''-\chi_2')\frac{A_2^\nu(x'')A_2^\nu(x')}
{x''x'M^2}
\Bigg]
\\
&\quad\times
\exp\Big[
-\tilde{a}(x'')\mathbf{p}_\perp^{\prime\prime 2}
-\tilde{a}(x')\mathbf{p}_\perp^{\prime 2}
\Big]\,.
\label{eq:T-odd_G14}
\end{aligned}
\end{equation}

where the normalization constants are defined as
\begin{equation}
\begin{aligned}
N^{\nu}_{F_{11}},\,N^{\nu}_{G_{11}}
&=
\left(
C_S^2N_S^2
+
C_A^2
\left(
\frac{1}{3}N_0^2+\frac{2}{3}N_1^2
\right)
\right)^\nu,
\\[2mm]
N^{\nu}_{F_{14}},\,N^{\nu}_{G_{14}}
&=
\left(
C_S^2N_S^2
+
C_A^2
\left(
\frac{1}{3}N_0^2-\frac{2}{3}N_1^2
\right)
\right)^\nu,
\\[2mm]
N^{\nu}_{F_{12}}, N^{\nu}_{G_{12}}
&=
\left(
C_S^2N_S^2
-\frac13 C_A^2N_0^2
\right)^\nu.
\end{aligned}
\end{equation}
with $C_A$ as in Eq.~\eqref{eq:flavor_decomposition}. The parameterized functions that appear in Eqs.~\eqref{Eq:T-even_F11}--\eqref{eq:T-odd_G14} are provided in Appendix~\ref{eq:F13andG13}, Eqs.~\eqref{eq:parameterized_function1}--\eqref{eq:parameterized_function2}. The remaining GTMDs, $F_{1,3}$ and $G_{1,3}$, are also given there for completeness. In the $T$-odd GTMDs, the FSI coupling $\alpha_{s}$ enters through $\chi_{1,2}$, and we set $e_1e_2/(4\pi)\to-C_F\alpha_s$ with $C_F=4/3$. 
Two features of these results are worth noting. First, the $T$-odd GTMDs follow from the $T$-even ones by weighting each pair of LFWFs with the difference of the corresponding FSI phases. They therefore vanish when the FSI is switched off. Second, at nonzero skewness $F_{1,2}$ and $G_{1,2}$ pick up terms proportional to $\boldsymbol{\Delta}_\perp^2$ that mix them with $F_{1,4}$ and $G_{1,1}$, respectively. At $\xi=0$ the mixing term in $F_{1,2}$ disappears, but the one in $G_{1,2}$ survives as long as $\boldsymbol{\Delta}_\perp\neq0$. 

In suitable kinematic limits the GTMDs reduce to the familiar TMDs and GPDs~\cite{Meissner:2009ww}. In the forward limit, $\xi=0$ and $\boldsymbol{\Delta}_\perp=0$, $F^{o,\nu}_{1,2}$ reduces to the Sivers function $f_{1T}^{\perp\nu}$~\cite{Maji:2017wwd} and $G^{e,\nu}_{1,2}$ to the worm-gear function $g_{1T}^{\nu}$~\cite{Maji:2017bcz}. The GTMDs $F_{1,4}$ and $G_{1,1}$ have no TMD or GPD counterpart. They are of particular interest because, in the same limit, they give the quark OAM and the quark spin--orbit correlation~\cite{Lorce:2011kd}. The canonical OAM $l_z^{\nu}$ of a quark with flavor $\nu$ in a longitudinally polarized proton, and the correlation $C_z^{\nu}$ between the quark spin and its OAM in an unpolarized proton, are given by the $\mathbf{p}_\perp^2$-weighted moments~\cite{Lorce:2011kd},
\begin{align}
l_z^{\nu}&=-\int\mathrm{d}x\,\mathrm{d}^2\mathbf{p}_{\perp}\,
\frac{\mathbf{p}_{\perp}^{2}}{M^2}\,
F^{e,\nu}_{1,4}(x,0,\mathbf{p}_{\perp}^{2},0,0),
\label{eq:Lz}\\
C_z^{\nu}&=\int\mathrm{d}x\,\mathrm{d}^2\mathbf{p}_{\perp}\,
\frac{\mathbf{p}_{\perp}^{2}}{M^2}\,
G^{e,\nu}_{1,1}(x,0,\mathbf{p}_{\perp}^{2},0,0).
\label{eq:Cz}
\end{align}

\begin{table}[htbp]
\centering
\setlength{\tabcolsep}{12pt}
\caption{ Canonical quark OAM $l_z^{\nu}$ and quark spin--orbit correlation $C_z^{\nu}$ for the $u$ and $d$ quarks, compared with other model calculations.}
\label{tab:comparison}
\begin{tabular}{c c c c c}
\hline\hline
Properties & LCCQM~\cite{Lorce:2011kd} & $\chi$QSM~\cite{Lorce:2011kd} & Lu et al.~\cite{Tan:2025gho} & This work \\
\hline
$l_z^u$ & $0.131$ & $0.073$ & $0.584$ & $0.256 \pm 0.023$\\
$l_z^d$ & $-0.005$ & $-0.004$ & $0.539$ & $ 0.201 \pm 0.001$\\
$C_z^u$ & $0.227$ & $0.130$ & $-0.584$ & $-0.284 \pm0.025$\\
$C_z^d$ & $0.187$ & $0.109$ & $-0.539$ & $-0.235 \pm 0.001$\\
\hline\hline
\end{tabular}
\end{table}

The numerical results for the quark canonical OAM, ($l_z^\nu$), and the spin–orbit correlation, ($C_z^\nu$), for the ($u$) and ($d$) quarks are {evaluated at the initial model scale ($\mu_0=0.313~\mathrm{GeV}$) and are presented in Table~\ref{tab:comparison}. No QCD evolution of the GTMDs or OAM distributions is included in the present analysis}. We then compare our results with those obtained in the light-cone constituent quark model (LCCQM)~\cite{Lorce:2011kd}, the chiral quark-soliton model ($\chi$QSM)~\cite{Lorce:2011kd}, and the scalar-diquark spectator model of Lu et al.~\cite{Tan:2025gho}. In the present model, we obtain negative values of $C_z^\nu$ for both the $u$- and $d$-quark sectors, with $C_z^u=-0.284\pm0.025$ and $C_z^d=-0.235\pm0.001$. Thus, the spin--orbit correlation has the same sign for both flavors, indicating  quark spin and OAM tend to be antialigned. This negative sign pattern is consistent with the results of the  scalar-diquark model considered by Lu
et al.~\cite{Tan:2025gho} although the numerical values differ. In contrast, the LCCQM and $\chi$QSM yield positive values of $C_z^\nu$ for both flavors.

For the canonical quark OAM, our model gives positive values for both flavors, with $l_z^u=0.256\pm0.023$ and $l_z^d=0.201\pm0.001$. These results indicate that the quark OAM tends to be aligned with the proton spin. Our results differ from the LCCQM and $\chi$QSM, where $l_z^u>0$ but $l_z^d<0$, indicating opposite signs of the $u$ and $d$ quark OAM contributions in those models. The scalar-diquark spectator model of Lu et al.~\cite{Tan:2025gho}, on the other hand, gives positive OAM for both flavors, with substantially larger values than those obtained in the present work. The differences in the magnitude of the quark canonical OAM among the various models motivate us to investigate its possible experimental signatures at future EIC and EicC facilities. In the following section, we explore the possibility of probing the quark canonical OAM obtained within our model through azimuthal asymmetries in exclusive $\pi^0$ production.

\section{The exclusive \texorpdfstring{$\pi^0$}{pi0} production}\label{sec:pi0production}
\begin{figure}[htbp]
    \centering
  \includegraphics[width=0.55\linewidth]{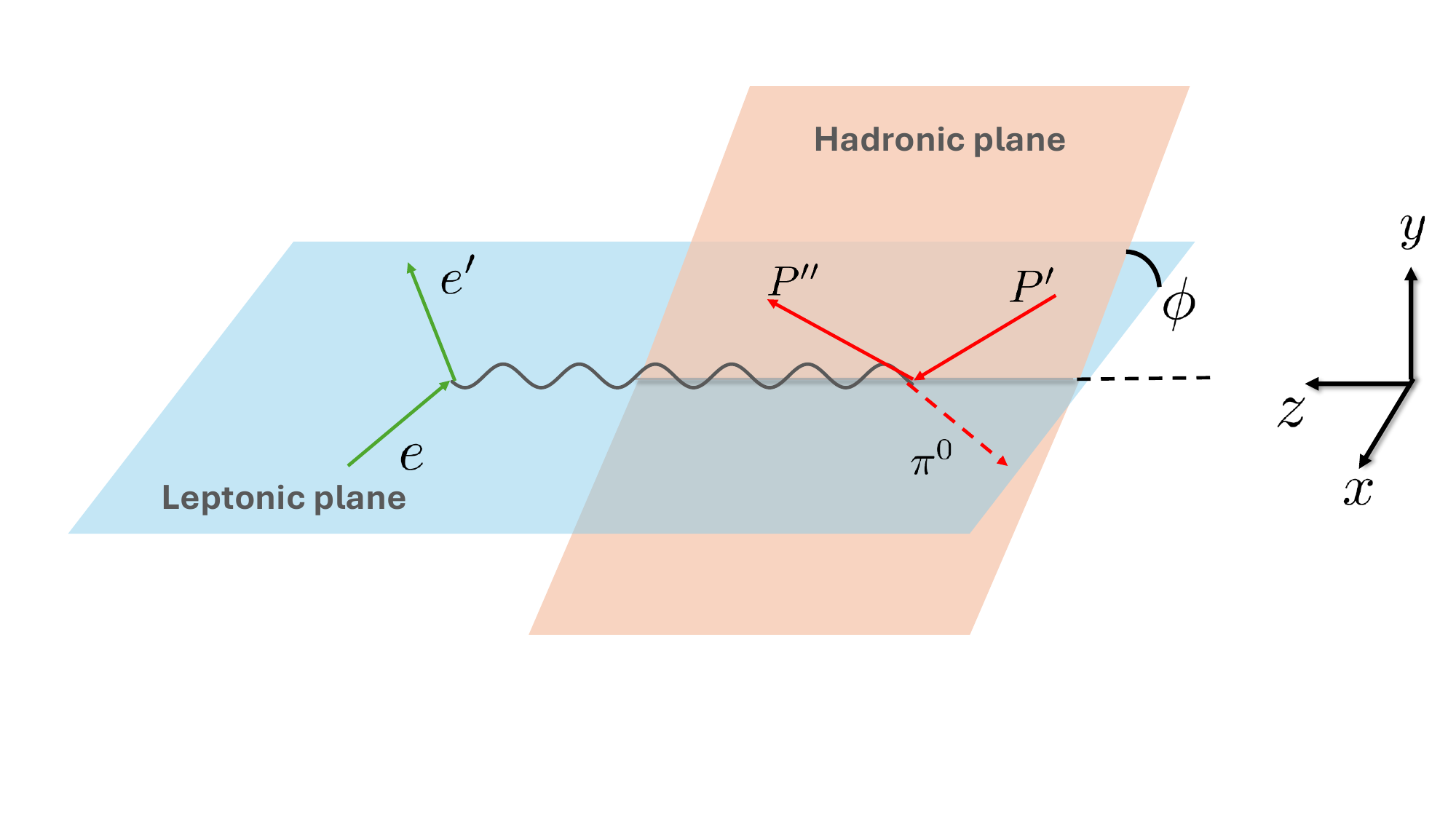}
    \caption{
   Kinematics of the exclusive $\pi^0$ production in electron-proton scattering.}
    \label{fig:pi0_diagram}
\end{figure}

The exclusive \(\pi^0\) electroproduction has recently been proposed as a promising channel for accessing OAM-sensitive quark GTMDs through azimuthal spin asymmetries~\cite{Bhattacharya:2023hbq}.  We consider
\begin{equation}
e(l) + p(P',\lambda') \rightarrow \pi^0(l_{\pi}) + e(l') + p(P'',\lambda'') .
\label{eq:exclusive_pi0-production}
\end{equation}
the kinematics for exclusive $\pi^0$ production are illustrated in Fig.~\ref{fig:pi0_diagram}. In this setup, $P'$ ($P''$) and $\lambda'$ ($\lambda''$) denote the momentum and helicity of the initial (final) proton, as defined in Eqs.~\eqref{eq:initial_momentum_of_P} and \eqref{eq:finial_momentum_of_P}. The momenta of the incoming (outgoing) electrons are labeled $l$ ($l'$), and the photon virtuality is given by $Q^2=-q^2=-(l-l')^2$. The momentum of the incident electron is parameterized as
\begin{equation}
l =
\left(
\frac{Q(1-y)}{y},
\frac{Q}{y},
\frac{Q\sqrt{1-y}}{y}
\right).
\label{eq:lepton_momentum}
\end{equation}
where $y=P'\cdot q/P'\cdot l\approx Q^2/(x_B s_{ep})$ is the fractional lepton momentum loss in the target rest frame and is also known as the inelasticity, with $x_B=Q^2/(2P'\cdot q)$ denoting the Bjorken variable and $s_{ep}=(l+P')^2$ is the squared $ep$ center-of-mass energy. In this process, we neglect the pion mass, i.e., $l_{\pi^0}^2=0$, to simplify the analysis. The momentum transfer $t$ is given in Eq.~\eqref{eq:transverse_momentum_square}, and at leading power the skewness parameter is related to the Bjorken $x_B$ by

\begin{equation}
\xi
=\frac{P'^{+}-P''^{+}}{P'^{+}+P''^{+}}
=-\frac{\Delta^+}{2P^+}
=\frac{x_B}{2-x_B}.
\end{equation}

At very small momentum transfer $t$, the exclusive $\pi^0$ production can receive significant contributions from the Primakoff process~\cite{Primakoff:1951iae}, 
as well as from its interference with the contribution of the gluon GTMD $F_{14}^{g}$~\cite{Bhattacharya:2023yvo}. In the present work, we focus on the  DGLAP region for quarks, characterized by $\xi \sim 0.1$, where the contributions from both the Primakoff process and the gluon-initiated process can be neglected~\cite{Bhattacharya:2023yvo}. In this region, the six leading-twist quark GTMDs contribute to the process, and the corresponding cross-section~\cite{Bhattacharya:2023hbq} is given by
\begin{equation}
\begin{aligned}
\frac{d\sigma_T}{dt\, dQ^2\, dx_B\, d\phi}
&=
\frac{(N_c^2-1)^2\,\alpha_{\mathrm{em}}^2\,\alpha_s^2\,f_\pi^2\,
\xi^3\,\mathbf{\Delta}_\perp^2}
{2N_c^4\,(1-\xi^2)\,Q^{10}(1+\xi)}
\left[1+(1-y)^2\right] \\
&\quad \times
\Bigg\{
\Big[
|\mathcal{F}_{1,1}+\mathcal{G}_{1,1}|^2
+ |\mathcal{F}_{1,4}+\mathcal{G}_{1,4}|^2
+ 2\frac{M^2}{\mathbf{\Delta}_\perp^2}
|\mathcal{F}_{1,2}+\mathcal{G}_{1,2}|^2
\Big] \\
&\qquad
+ \cos(2\phi)\, a
\Big[
-|\mathcal{F}_{1,1}+\mathcal{G}_{1,1}|^2
+ |\mathcal{F}_{1,4}+\mathcal{G}_{1,4}|^2
\Big] \\
&\qquad
+ \lambda \sin(2\phi)\,
2a\,\mathrm{Re}
\Big[
\big(i\mathcal{F}_{1,4}+i\mathcal{G}_{1,4}\big)
\big(\mathcal{F}_{1,1}^\ast+\mathcal{G}_{1,1}^\ast\big)
\Big]
\Bigg\}.
\label{eq:total_cross_section}
\end{aligned}
\end{equation}
where $\phi=\phi_{l_{\perp}}-\phi_{\Delta_{\perp}}$, $a=2(1-y)/[1+(1-y)^2]$ and $\lambda$ is the helicity of the longitudinally polarized proton target. Here, $N_c=3$ is the number of quark colors, $\alpha_{em}=1/137$ is electromagnetic coupling constant, and $\alpha_s$ is strong coupling constant, which is set to $0.3$ in this work. The pion decay constant is given by $f_{\pi}=131~\text{MeV}$. The quantities $\mathcal{F}_{1,m}$ and $\mathcal{G}_{1,m}$, with $m=1,2,4$, are the complex convolutions of the quark GTMDs $F_{1,m}$ and $G_{1,m}$ with the pion distribution amplitude (DA) $\Phi_{\pi}(z)$ and the hard-scattering kernels~\cite{Bhattacharya:2023hbq}. The corresponding complex convolutions of the GTMDs are expressed as follows:
\begin{widetext}
\begin{align}
\mathcal{F}_{1,1}&=\int_{\xi}^{1}\mathrm{d}x\int_0^1\mathrm{d}z\;
\tilde{F}^{(0)}_{1,1}(x,\xi,\boldsymbol{\Delta}_\perp)\,
\frac{x^{2}(1-z+z^{2})}{z^{2}(1-z)^{2}}\,\Phi_\pi(z),
\label{eq:f11}\\
\mathcal{F}_{1,2}&=\int_{\xi}^{1}\mathrm{d}x\int_0^1\mathrm{d}z\;
\tilde{F}^{(1)}_{1,2}(x,\xi,\boldsymbol{\Delta}_\perp)\,
\frac{x\,\xi(1-\xi^{2})(1-z+z^{2})}{z^{2}(1-z)^{2}}\,\Phi_\pi(z),
\label{eq:f12}\\
\mathcal{F}_{1,4}&=\int_{\xi}^{1}\mathrm{d}x\int_0^1\mathrm{d}z\;
\tilde{F}^{(1)}_{1,4}(x,\xi,\boldsymbol{\Delta}_\perp)\,
\frac{x\,\xi(1-z+z^{2})}{z^{2}(1-z)^{2}}\,\Phi_\pi(z),
\label{eq:f14}\\
\mathcal{G}_{1,1}&=\int_{\xi}^{1}\mathrm{d}x\int_0^1\mathrm{d}z\;
\tilde{G}^{(1)}_{1,1}(x,\xi,\boldsymbol{\Delta}_\perp)\,
\frac{x^{2}(1+2z)+\xi^{2}}{z^{2}}\,\Phi_\pi(z),
\label{eq:g11}\\
\mathcal{G}_{1,2}&=\int_{\xi}^{1}\mathrm{d}x\int_0^1\mathrm{d}z\;
\tilde{G}^{(1)}_{1,2}(x,\xi,\boldsymbol{\Delta}_\perp)\,
(1-\xi^{2})\,\frac{x^{2}(1+2z)+\xi^{2}}{z^{2}}\,\Phi_\pi(z),
\label{eq:g12}\\
\mathcal{G}_{1,4}&=\int_{\xi}^{1}\mathrm{d}x\int_0^1\mathrm{d}z\;
\tilde{G}^{(0)}_{1,4}(x,\xi,\boldsymbol{\Delta}_\perp)\,
\frac{x\left[x^{2}(1-2z)+\xi^{2}(1+4z)\right]}{\xi\,z^{2}}\,\Phi_\pi(z).
\label{eq:g14}
\end{align}
\end{widetext}
where $\tilde{X}^{(n)}_{1,m}$, with $X\in\{F,G\}$ and $n=0,1$, denotes the $\mathbf{p}_\perp^2$-weighted moment of the $\pi^0$ flavor combination of the GTMD $X_{1,m}^{\nu}$, divided by the double poles of the hard part,
\begin{equation}
\tilde{X}^{(n)}_{1,m}(x,\xi,\mathbf{\Delta}_\perp)
=
\int d^2 \mathbf{p}_\perp
\left(\frac{\mathbf{p}_\perp^2}{M^2}\right)^n
\frac{1}{\sqrt{2}}
\frac{\left(
\frac{2}{3} X^{u}_{1,m}
+
\frac{1}{3} X^{d}_{1,m}
\right)}{(x+\xi-i\epsilon)^2 (x-\xi+i\epsilon)^2}\,.
\label{eq:GTMD_moment}
\end{equation}
where $X_{1,m}^u$ and $X_{1,m}^d$ are the $u$- and $d$-quark GTMDs. We use the full complex GTMDs, $X=X^{e}+iX^{o}$, so both the $T$-even and $T$-odd parts enter the amplitudes. For the pion DA we take the asymptotic form $\Phi_\pi(z)=6z(1-z)$, where $z$ is the longitudinal momentum fraction of the quark in the $\pi^0$. 
This form of the pion DA has been widely adopted in phenomenological studies of $\pi^0$ production~\cite{Tan:2025gho, Bhattacharya:2023yvo, Bhattacharya:2017bvs, Goloskokov:2009ia}. It also keeps our results directly comparable to the existing experimental measurements, particularly those from the CLAS experiment at JLab~\cite{CLAS:2014jpc}, while providing a consistent framework for future investigations of the predicted signals at the EIC and EicC.

Both the $z$ and the $x$ integrals in Eqs.~\eqref{eq:f11}--\eqref{eq:g14} are divergent and must be regularized. In particular, the hard-scattering contribution exhibits endpoint divergences in the $z$ integration as $z \to 0$ and $z \to 1$, {a feature that typically indicates a breakdown of factorization.} A practical {phenomenological} regularization procedure is to incorporate the intrinsic transverse-momentum dependence of
the pion DA~\cite{Goloskokov:2005sd, Goloskokov:2006hr, Sun:2021gmi}. This modification effectively shifts the limit of integration  from $\int_{0}^{1} {\rm d}z$ to $\int_{\langle \mathbf{k}_{\perp}^2 \rangle/Q^2}^{1-{\langle \mathbf{k}_{\perp}^2 \rangle/Q^2}} {\rm d}z$~\cite{Goloskokov:2007nt}, where $\langle \mathbf{k}_{\perp}^2 \rangle$ denotes the mean squared transverse momentum of
the quark in the pion. {In the present analysis, we adopt the value 
$\langle \mathbf{k}_{\perp}^2 \rangle = 0.04^{+0.0225}_{-0.0175}\,\text{GeV}^2$, 
motivated by a fit to the JLab experimental data~\cite{CLAS:2014jpc}, 
which has also been employed in various phenomenological studies~\cite{Bhattacharya:2023hbq, Tan:2025gho}.} On the other hand, the $x$ integral becomes divergent due to the interplay between the singular behavior of the quark GTMDs at $x=\pm\xi$, and the double poles in Eq.~\eqref{eq:GTMD_moment}. This divergence can be addressed by shifting the double poles from $1/(x-\xi+i\epsilon)^2$ to $1/(x-\xi-\frac{\langle \mathbf{k}_{\perp}^{2}\rangle}{Q^{2}}+i\epsilon)^2$ (with an analogous modification in the negative $x$ region). An analogous shift was proposed in Ref.~\cite{Anikin:2002wg} to regulate the
 divergence mentioned above. 
 
 The integration range $-1 \leq x \leq 1$ can be separated into three kinematic regions: (i) the DGLAP region, $-1 \leq x < -\xi$, corresponding to antiquark distributions; (ii) the ERBL region, $-\xi \leq x \leq \xi$, associated with quark--antiquark pair distributions; and (iii) the DGLAP region, $\xi < x \leq 1$, corresponding to quark distributions~\cite{Lorce:2011dv}. Since our model is restricted to the valence-quark Fock sector and the GTMDs are valid only in the quark DGLAP region, we restrict the $x$ integration to $\xi<x\le1$. We evaluated the $x$ integral by using Sokhotsky-Plemelj formula~\cite{Galapon2016, Fox1957} for a second-order pole as,
\begin{equation}
 \begin{aligned}
\int_{\xi}^{1} {\rm d}x\,
\frac{f(x)}{(x-\xi-\langle \mathbf{k}_\perp^2\rangle/Q^2+i\epsilon)^2}
&=
\operatorname{F.P.}\!
\int_{\xi}^{1} {\rm d}x\,
\frac{f(x)}{(x-\xi-\langle \mathbf{k}_\perp^2\rangle/Q^2)^2}
+ i\pi
\int_{\xi}^{1} {\rm d}x\,
f(x)\,
\delta'\!\left(x-\xi-\frac{\langle \mathbf{k}_\perp^2\rangle}{Q^2}\right)
\\[0.5em]
&=
\lim_{\epsilon\to 0^+}
\Bigg[
\int_{\xi}^{\xi+\frac{\langle \mathbf{k}_\perp^2\rangle}{Q^2}-\epsilon}
{\rm d}x\,
\frac{f(x)-f\!\left(\xi+\frac{\langle \mathbf{k}_\perp^2\rangle}{Q^2}\right)}
{(x-\xi-\langle \mathbf{k}_\perp^2\rangle/Q^2)^2}
+\int_{\xi+\frac{\langle \mathbf{k}_\perp^2\rangle}{Q^2}+\epsilon}^{1}
{\rm d}x\,
\frac{f(x)-f\!\left(\xi+\frac{\langle \mathbf{k}_\perp^2\rangle}{Q^2}\right)}
{(x-\xi-\langle \mathbf{k}_\perp^2\rangle/Q^2)^2}
\Bigg]
\\[0.5em]
&\quad
+ f\!\left(\xi+\frac{\langle \mathbf{k}_\perp^2\rangle}{Q^2}\right)
\frac{\xi-1}
{\bigl(1-\xi-\langle \mathbf{k}_\perp^2\rangle/Q^2\bigr)
\langle \mathbf{k}_\perp^2\rangle/Q^2}
- i\pi
\left.\frac{{\rm d}f(x)}{{\rm d}x}\right|_{x=\xi+\langle \mathbf{k}_\perp^2\rangle/Q^2}.
\label{eq:Sokhotski–Plemelj
formula}
\end{aligned}
\end{equation}
where $\operatorname{F.P.}$ denotes the Hadamard finite part prescription. The polarization-dependent part of the total cross-section in Eq.~\eqref{eq:total_cross_section} clearly shows that the quark OAM leaves a distinct $\sin(2\phi)$ azimuthal signature in the longitudinal single target-spin asymmetry, through the interference involving the GTMD $F_{1,4}$, whose $T$-even component is related to the canonical quark OAM. However, the observable is determined by the imaginary part of the interference between the corresponding complex convolutions and can also receive contributions from the other GTMDs entering the same amplitude. 
Here, $\phi$ denotes the azimuthal angle between the scattered lepton and the recoil proton, as shown in Fig.~\ref{fig:pi0_diagram}. The numerical results for the asymmetry 
and the unpolarized cross-section presented in 
Ref.~\cite{Bhattacharya:2023hbq} were obtained by neglecting the 
contribution from the GTMD $G_{1,1}$. Furthermore, only the pole 
contributions associated with the imaginary parts of the GTMD 
moments $\mathcal{F}_{1,2}$, $\mathcal{F}_{1,4}$, and 
$\mathcal{G}_{1,4}$ were retained, whereas both the real and 
imaginary parts of $\mathcal{F}_{1,1}$ and $\mathcal{G}_{1,2}$ 
were included in their numerical analysis. Subsequently, 
Ref.~\cite{Tan:2025gho} investigated the asymmetry within a scalar 
diquark spectator model, considering only the $T$-even components 
of the GTMDs. In contrast to these studies, the present work 
incorporates both scalar and axial-vector diquark configurations 
and includes all six $T$-even and $T$-odd GTMDs given in 
Eqs.~\eqref{Eq:T-even_F11}--\eqref{eq:T-odd_G14}, retaining both 
the real and imaginary parts of the corresponding convolution 
integrals. This extended treatment enables us to investigate 
the interplay between the $T$-even and $T$-odd GTMD contributions 
and provides a more comprehensive assessment of their role in 
the asymmetry and the unpolarized cross-section within the 
adopted framework.
\section{NUMERICAL RESULTS AND DISCUSSION}\label{sec:results}
 We now present the LFQDM predictions for the $\sin(2\phi)$ target-spin asymmetry and for the unpolarized cross-section of exclusive $\pi^0$ production. Throughout, the $x$ integration is restricted to the quark DGLAP region, $\xi<x\le1$, as discussed in Sec.~\ref{sec:pi0production}. We also test the model against the CLAS measurement of the unpolarized cross-section at JLab~\cite{CLAS:2014jpc}.

\subsection{The \texorpdfstring{$\sin(2\phi)$}{sin(2phi)} azimuthal asymmetries}
\begin{figure*}[t]
\centering
\includegraphics[width=0.48\textwidth]{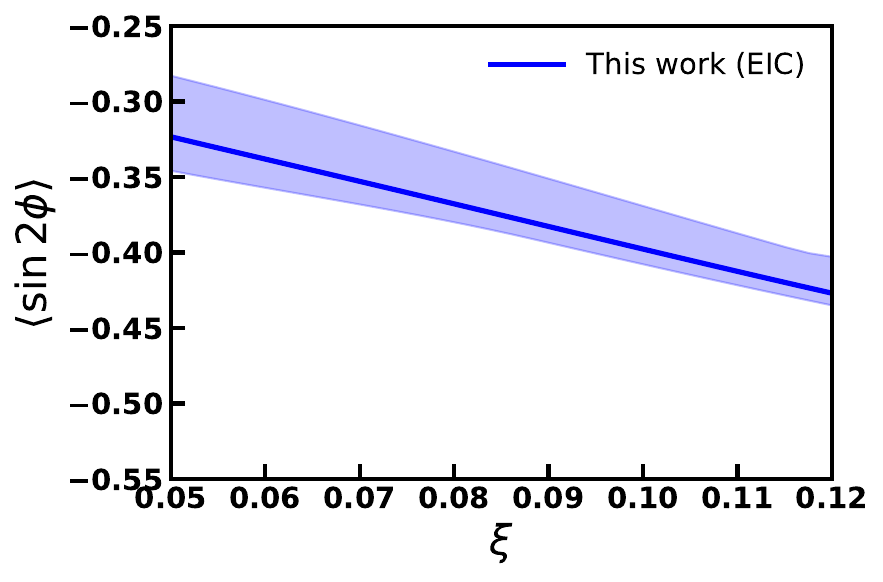}
\hfill
\includegraphics[width=0.48\textwidth]{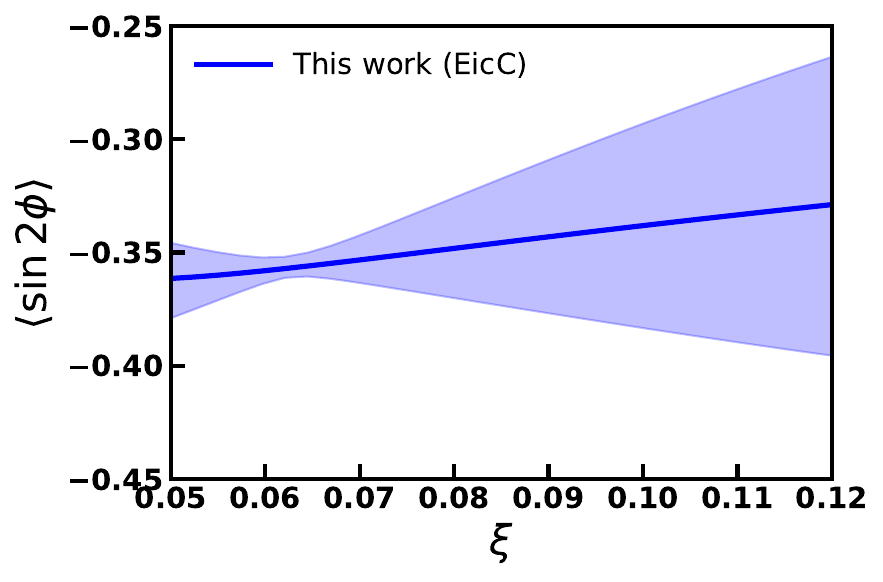}
\includegraphics[width=0.48\textwidth]{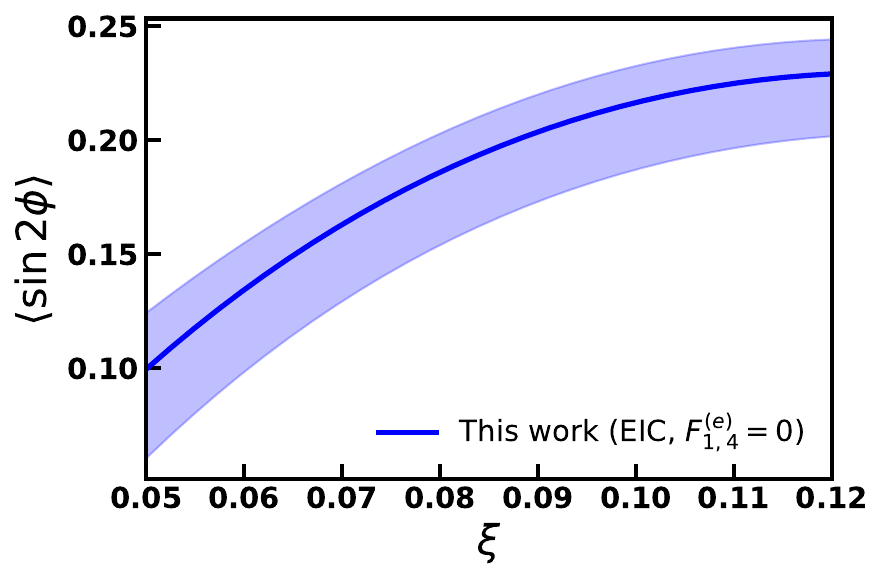}
\hfill
\includegraphics[width=0.48\textwidth]{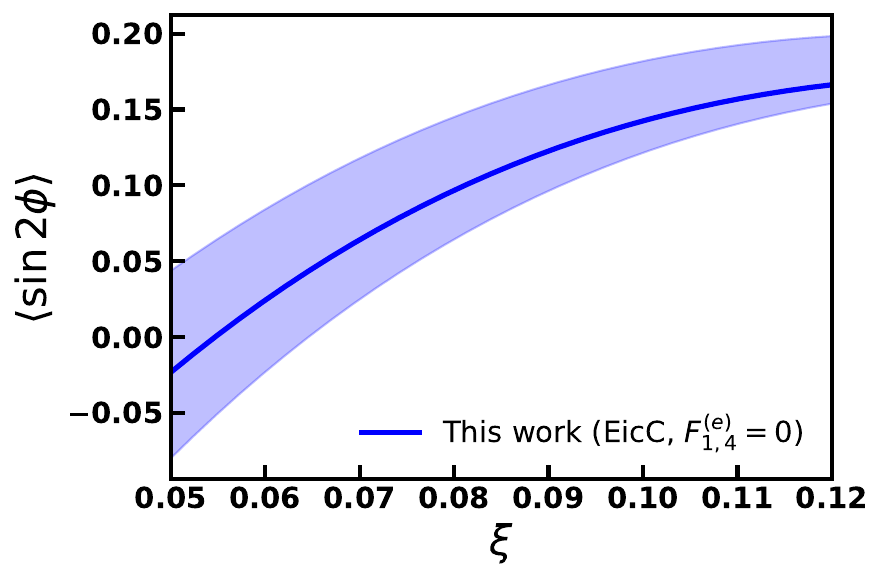}
\caption{The $\langle\sin(2\phi)\rangle$ asymmetry of 
Eq.~\eqref{eq:asymmetry} as a function of $\xi$, integrated over 
$\phi$ and $t$, at EIC ($Q^2=10~\mathrm{GeV}^2$, 
$\sqrt{s_{ep}}=100~\mathrm{GeV}$; left panels) and EicC 
($Q^2=3~\mathrm{GeV}^2$, $\sqrt{s_{ep}}=16~\mathrm{GeV}$; 
right panels) kinematics. The upper panels include all relevant 
GTMD contributions, while the lower panels correspond to 
$F_{1,4}^{(e)}=0$, with all other contributions retained. 
The solid lines and shaded bands represent the central values 
and parameter uncertainties, respectively.}
\label{fig:asymetry}
\end{figure*}

Following Ref.~\cite{Bhattacharya:2023hbq}, we present numerical predictions for the $\sin(2\phi)$ azimuthal asymmetry as a probe of quark canonical OAM at the EIC and EicC. The average value of the $\sin(2\phi)$ azimuthal asymmetry is defined as follows:

\begin{equation}
\left\langle \sin(2\phi) \right\rangle
=
\frac{
\displaystyle \int \frac{d\Delta\sigma}{d\mathcal{P}.S.}\,
\sin(2\phi)\,d\mathcal{P}.S.
}{
\displaystyle \int \frac{d\sigma}{d\mathcal{P}.S.}\,d\mathcal{P}.S.
}.
\label{eq:asymmetry}
\end{equation}
where $\Delta\sigma = \sigma(\lambda = 1) - \sigma(\lambda = -1)$, and $d\mathcal{P}.\mathcal{S.} = d\phi\,dt$. In the DGLAP region for quarks, i.e., $\xi<x\leq1$, the real part of the GTMD $F_{1,4}^{(e)\nu}$, which is associated with the quark canonical OAM, leaves a distinct signature in the asymmetry given in Eq.~\eqref{eq:asymmetry}. In {the upper panelsF of} Fig.~\ref{fig:asymetry}, we present the numerical results for the asymmetry in two different kinematic regimes: the left panel corresponds to the EIC kinematics with $Q^2=10~\text{GeV}^2$ and $\sqrt{s_{ep}}=100~\text{GeV}$, while the right panel corresponds to the EicC kinematics with $Q^2=3~\text{GeV}^2$ and $\sqrt{s_{ep}}=16~\text{GeV}$. The results are obtained after integrating over the azimuthal angle $\phi\in[0,2\pi]$ and the momentum transfer $t\in[-0.5~\text{GeV}^2,-4\xi^2M^2/(1-\xi^2)]$. The solid blue line represents the central value, while the light-blue band indicates the corresponding uncertainty arising from the model parameters {and the phenomenological regularization of endpoint singularities through the intrinsic transverse momentum of the quark inside the pion.} 
Both the qualitative and quantitative behaviors of the asymmetry differ between the EIC and EicC kinematic regimes in our model. Whereas, the scalar diquark model exhibits a comparable behavior in the two kinematic regimes~\cite{Tan:2025gho}. This difference can be attributed to the GTMDs considered in the two approaches: in the present work, both $T$-even and $T$-odd GTMDs are included, whereas the scalar diquark model calculation considers only the $T$-even contributions~\cite{Tan:2025gho}.

For the EIC, the asymmetry in our model is negative and decreases steadily with increasing $\xi$, such that its magnitude grows almost linearly toward larger $\xi$. For the EicC, the asymmetry is also negative but exhibits the opposite behavior, increasing smoothly with $\xi$, so that its magnitude becomes smaller at larger $\xi$. The error band remains nearly uniform for the EIC, whereas for the EicC it is very narrow at small $\xi$ and gradually widens as $\xi$ increases. According to our predictions, the EIC kinematics at larger $\xi$ provide the most favorable regime, where the asymmetry reaches its largest magnitude with a narrow and nearly uniform error band. In contrast, the EicC is most sensitive at small $\xi$, where the predicted asymmetry has a slightly larger magnitude and the uncertainty is smallest, while the signal weakens and the error band widens toward larger $\xi$. The two facilities are therefore complementary, providing sensitivity to the larger-$\xi$ region at the EIC and the small-$\xi$ region at the EicC. Within our model, the predicted $\sin 2\phi$ modulation is sizable and negative in both kinematic regimes, suggesting that this asymmetry could provide a promising signature for probing the quark canonical OAM at future EIC and EicC facilities.

{The lower panel of Fig.~\ref{fig:asymetry} shows the predicted asymmetry after removing the $T$-even component of the $F_{1,4}$ GTMD, i.e., $F_{1,4}^{e}=0$, which is associated with the canonical quark OAM, while keeping all other contributions unchanged. Interestingly, the resulting asymmetry exhibits a behavior opposite to that shown in the upper panel, where $F_{1,4}^{e}$ is retained. Specifically, the asymmetry increases from approximately $0.10$ to $0.23$ for the EIC kinematics, while for the EicC kinematics it varies from approximately $-0.02$ to $0.16$, displaying a slightly curved behavior. This marked change in both the sign and the kinematic dependence demonstrates the significant influence of $F_{1,4}^{e}$ on the predicted asymmetry and highlights the sensitivity of this observable to the canonical quark OAM contribution.}

\subsection{Unpolarized cross-section}
\begin{figure*}[t]
\centering
\includegraphics[width=0.48\textwidth]{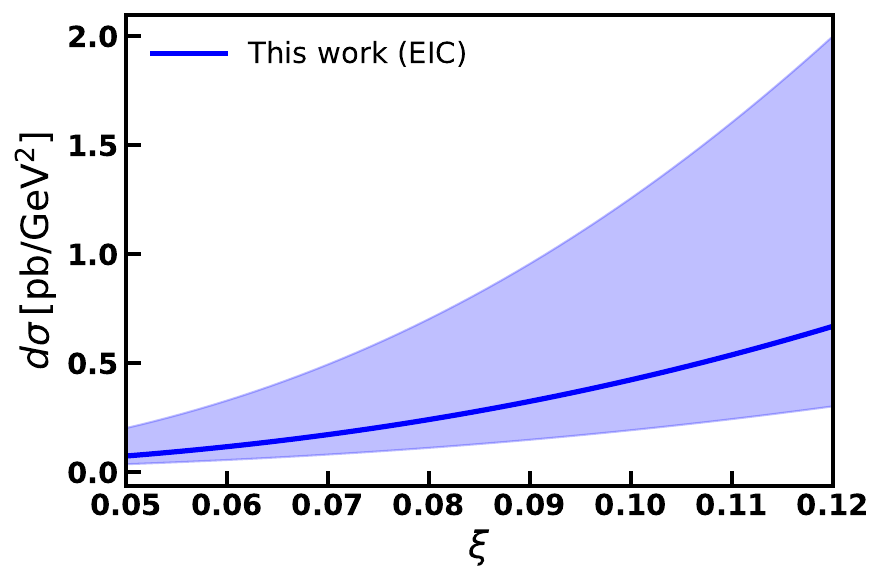}
\hfill
\includegraphics[width=0.48\textwidth]{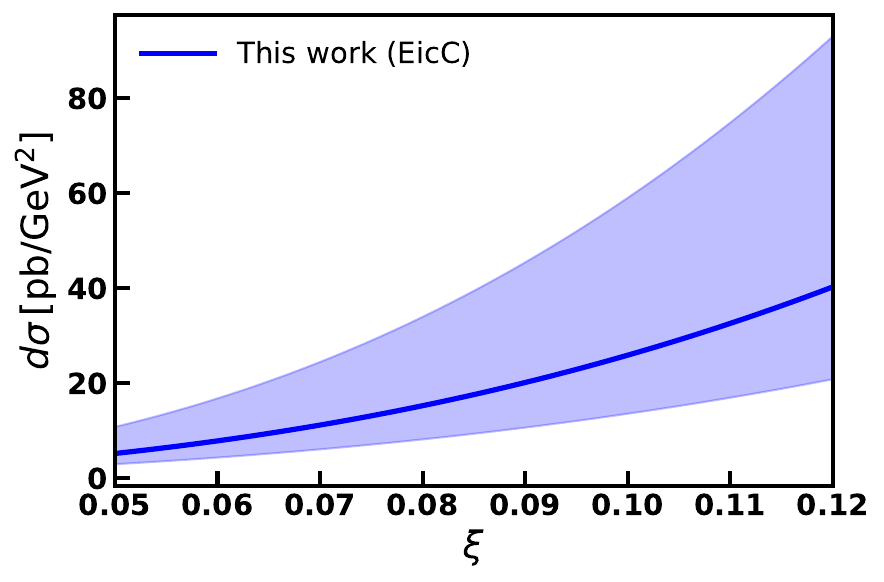}
\caption{Unpolarized cross-section from Eq.~\eqref{eq:total_cross_section} as a function of $\xi$, integrated over $\phi$ and $t$. Left: EIC kinematics, $Q^2=10~\mathrm{GeV}^2$ and $\sqrt{s_{ep}}=100~\mathrm{GeV}$. Right: EicC kinematics, $Q^2=3~\mathrm{GeV}^2$ and $\sqrt{s_{ep}}=16~\mathrm{GeV}$.}
\label{fig:unpolarized cross_section}
\end{figure*}

In this subsection, we study the numerical results for the unpolarized cross-section for exclusive
$\pi^0$ production in LFQDM, which are shown in Fig.~\ref{fig:unpolarized cross_section} as a
function of the skewness parameter $\xi$, after integrating over the
azimuthal angle $\phi \in[0, 2\pi]$ and the momentum transfer $t \in [-0.5\hspace{0.2em} \text{GeV}^2, -4\xi^2M^2/(1-\xi^2) ]$. For both EIC and
EicC kinematics, the cross-section increases monotonically with
$\xi$. However, we observe that the unpolarized cross-section exhibits a reasonable magnitude at EicC energy, whereas it is relatively small at EIC energy. For the EIC kinematics,
with $Q^2=10~\mathrm{GeV}^2$ and $\sqrt{s_{ep}}=100~\mathrm{GeV}$,
the cross-section remains relatively small, increasing from about
$0.07$ to $0.65~\mathrm{pb/GeV}^2$ over the range
$0.05\leq\xi\leq0.12$. In contrast, for the EicC kinematics, with
$Q^2=3~\mathrm{GeV}^2$ and $\sqrt{s_{ep}}=16~\mathrm{GeV}$, the cross
section is considerably larger, increasing from approximately
$5$ to $40~\mathrm{pb/GeV}^2$ over the same $\xi$ range. This
difference reflects the strong sensitivity of the exclusive $\pi^0$ production cross-section to the underlying collider kinematics,
particularly to the available center-of-mass energy and the hard
scale $Q^2$. 

\begin{figure}[htbp]
    \centering
    \includegraphics[width=0.48\linewidth]{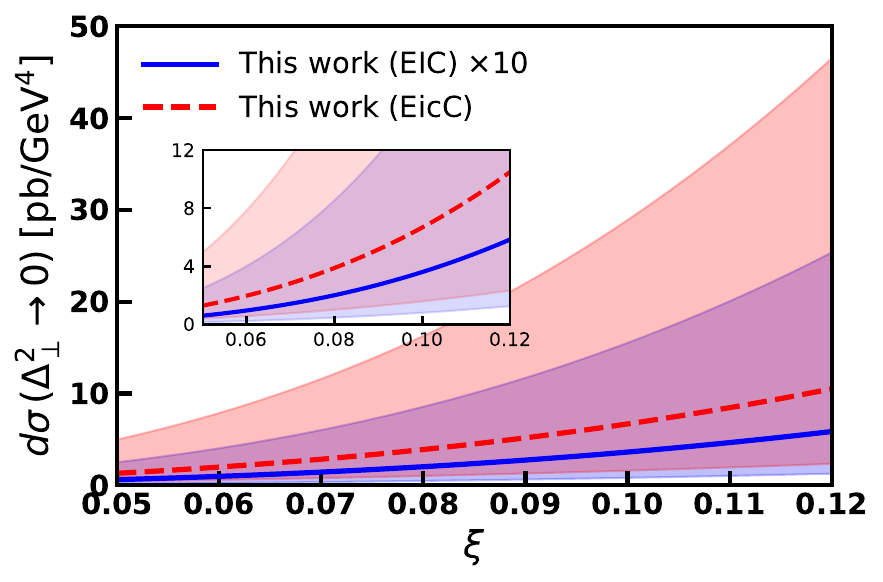}
    \caption{The unpolarized cross section as a function of $\xi$ in the limit $\mathbf{\Delta}_{\perp}^2\to 0$ for EIC (blue solid, scaled by 10) and EicC (red dashed) kinematics, with $Q^2=10$ (3) $\mathrm{GeV}^2$ and $\sqrt{s_{ep}}=100$ (16) $\mathrm{GeV}$, respectively. The shaded bands represent model-parameter uncertainties, while the inset shows a magnified view of the curves.}
    \label{fig:probing Quark sivers function}
\end{figure}

A noteworthy feature of the unpolarized cross-section for exclusive
$\pi^0$ production is that it receives contributions from GTMDs
related to the quark Sivers and worm-gear distributions
~\cite{Bhattacharya:2024dsb}. In particular, the relations: 
$[F_{1,2}^{(o)\nu}]|_{\Delta=0}=-f_{1T}^{\perp\nu}$, and
$[G_{1,2}^{(e)\nu}]|_{\Delta=0}=g_{1T}^{\nu}$ imply that these
distributions leave a trace in the unpolarized cross-section. A convenient way to filter out the contribution coming from both the quark Sivers function and worm-gear function from unpolarized part of the cross-section in Eq.~\eqref{eq:total_cross_section} is to take the limit $\mathbf{\Delta}_\perp \to 0$, in which only these two helicity-flip terms contribute. This is strange because the Sivers function is conventionally known to be accessed through a process involving a transversely polarized target~\cite{HERMES:2009lmz,HERMES:2004mhh}. Thus,
the unpolarized cross-section in the limit $\mathbf{\Delta}_\perp \to 0$ for exclusive $\pi^0$ production  provides an opportunity to investigate the signal of the quark Sivers and worm-gear distributions
predicted by our model~\cite{Maji:2017bcz,Maji:2017wwd}. To investigate this signal, we present the prediction of the unpolarized part of the cross-section in Eq.~\eqref{eq:total_cross_section}, after integrating over the azimuthal angle $\phi\in[0,2\pi]$ and taking the limit $\mathbf{\Delta}_\perp \to 0$, in Fig.~\ref{fig:probing Quark sivers function}. For both EIC and EicC kinematic regimes, the cross-section exhibits a monotonic increase with the skewness parameter $\xi$. We also observe that the cross-section in the EicC kinematic regime is substantially larger than that in the EIC regime. For clarity, the EIC results have been multiplied by a factor of 10 to facilitate comparison. Notably, the EicC cross-section remains larger even after this rescaling of the EIC results.

\subsection{Comparison with CLAS data}

\begin{figure}[htbp]
    \centering
    \includegraphics[width=0.45\linewidth]{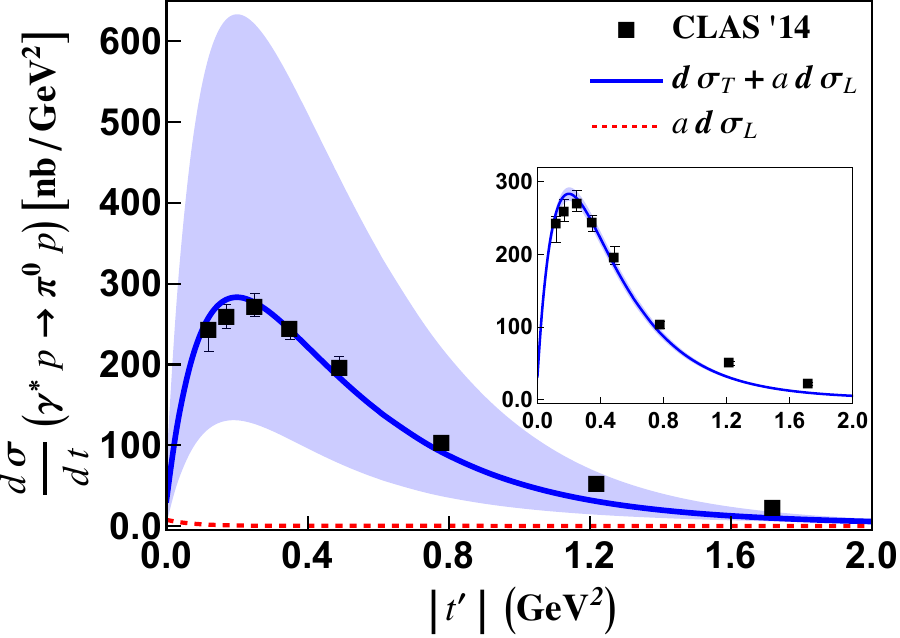}
    \caption{The unpolarized differential cross-section ${\rm d}\sigma_T/{\rm d}t+a~{\rm d}\sigma_L/{\rm d}t$ presented as a function of $|t'|$ at $Q^2=2.21~\mathrm{GeV}^2$ and $x_B=0.28$,
compared with the CLAS data~\cite{CLAS:2014jpc}. The inset shows the uncertainty band arising only from the LFQDM parameters, without varying the regularization scale, i.e., $\langle \mathbf{k}_{\perp}^{2}\rangle=0.04~\textrm{GeV}^{2}$.}
    \label{fig:unpolarized cross_section JLab}
\end{figure}

As a test of the LFQDM, we compare our predictions for the unpolarized differential cross-section with the CLAS data of exclusive $\pi^0$ production at JLab~\cite{CLAS:2014jpc}. Since these measurements were performed at CLAS energy, target-mass corrections must be taken into account. Using the virtual-photon flux prescription of Ref.~\cite{Hand:1963bb}, we obtain the transverse component of unpolarized differential cross-section ${\rm d}\sigma_T/{\rm d}t$, including mass corrections, directly from the unpolarized contribution to Eq.~\eqref{eq:total_cross_section} (see Supplemental Material of Ref.~\cite{Bhattacharya:2023hbq}):

\begin{align}
\frac{{\rm d}\sigma_T}{{\rm d}t} &= \frac{2\pi^2\alpha_s^2\,\alpha_{em}\,f_\pi^2\,(N_c^2-1)^2\,\xi^3\,\mathbf{\Delta}_\perp^2}
{N_c^4\,(1-\xi^2)(1-\xi)\,Q^6\sqrt{\Lambda(W^2,-Q^2,M^2)}}\left[\,|\mathcal{F}_{1,1}+\mathcal{G}_{1,1}|^2+|\mathcal{F}_{1,4}+\mathcal{G}_{1,4}|^2
+\frac{2M^2}{\mathbf{\Delta}_\perp^2}\,|\mathcal{F}_{1,2}+\mathcal{G}_{1,2}|^2\right]\,.
\label{eq:sigmaT_CLAS}
\end{align}
where $\Lambda(x,y,z)=x^2+y^2+z^2-2xy-2xz-2yz$ and $W^2=(P'+q)^2$ is the squared center-of-mass energy of the $\gamma^*p$ system. The CLAS measurement corresponds to the combination $\frac{{\rm d}\sigma_T}{{\rm d}t}+a\,\frac{{\rm d}\sigma_L}{{\rm d}t}$, where $\frac{d\sigma_L}{dt}$ is the cross-section initiated by longitudinally polarized virtual photons and $a$ is the ratio of the
longitudinal to transverse photon fluxes; it coincides with the parameter $a$ defined below Eq.~\eqref{eq:total_cross_section}. The evaluation of the longitudinal contribution within the leading-twist
collinear framework is discussed in Appendix~\ref{eq:Longitudinal virtual-photon contribution to pi0 production}.

In Fig.~\ref{fig:unpolarized cross_section JLab}, we present the combined cross-section, $\frac{{\rm d}\sigma_T}{{\rm d}t}+a\,\frac{{\rm d}\sigma_L}{{\rm d}t}$, as a function of $|t'|=|t+\frac{4\xi^2M^2}{(1-\xi^2)}|$, and compare our results with the CLAS data at $Q^2=2.21~\mathrm{GeV}^2$ and $x_B=0.28$~\cite{CLAS:2014jpc}. For completeness, we also show the longitudinal contribution, $a\,\frac{{\rm d}\sigma_L}{{\rm d}t}$, separately. This contribution comes from the helicity-dependent GPDs $\widetilde{H}(x,\xi,t)$ and $\widetilde{E}(x,\xi,t)$~\cite{Guichon:1998xv, Mankiewicz:1997uy}, both of which have been calculated within our model and reported in Ref.~\cite{Maji:2017ill}. We observe that the longitudinal contribution is negligibly small throughout the entire $|t'|$ range considered, consistent with the findings reported in Ref.~\cite{Goloskokov:2022rtb}. This suppression arises from a substantial cancellation between the contributions associated with the $u$- and $d$-quark GPDs~\cite{Goloskokov:2009ia}. Since the longitudinal contribution is negligibly small, the measured cross-section is predominantly governed by transversely polarized virtual photons. Consequently, the observed yield is primarily sensitive to the twist-3 level contributions entering Eq.~\eqref{eq:sigmaT_CLAS}. Our calculation shows good agreement with the CLAS data in the small and intermediate $|t'|$ regions, successfully reproducing the overall behavior of the measured cross-section. However, at larger values of $|t'|$, our model slightly underestimates the experimental data. {The inset shows the uncertainty band arising solely from the LFQDM parameters, without varying the regularization scale. The relatively wider bands in the main plots result predominantly from the uncertainty in \(\langle \mathbf{k}_{\perp}^{2}\rangle=0.04^{+0.0225}_{-0.0175}\,\mathrm{GeV}^{2}\), which enters both the regularization of the endpoint singularities in the \(z\)-integral and the shifting of the double poles in the GTMD convolutions. This pronounced sensitivity highlights the limitations of the collinear twist-3 framework and its dependence on the phenomenological regularization prescription.}
Overall, the good agreement with the CLAS data~\cite{CLAS:2014jpc} provides phenomenological support for the LFQDM framework and strengthens confidence in its applicability to investigating quark OAM-sensitive observables in exclusive $\pi^0$ production at future EIC and EicC experiments.

\section{SUMMARY}\label{sec:conclusion}
In this work, we investigated the $\sin(2\phi)$ azimuthal angular correlation in exclusive $\pi^0$ production from electron--proton collisions with a longitudinally polarized proton target. This asymmetry provides a potential probe of the quark canonical OAM associated with the Jaffe--Manohar sum rule. To study this process, we employed a LFQDM with wavefunctions constructed from soft-wall AdS/QCD. The FSIs were incorporated through a spin-dependent phase in the wave functions, thereby generating the $T$-odd contributions. Within this framework, we calculated the relevant $T$-even and $T$-odd GTMDs in the DGLAP region.

Using the obtained $T$-even GTMDs, $F_{1,4}^e$ and $G_{1,1}^e$ in the forward limit, we extracted the quark canonical OAM and spin-orbit corelation factor and then compared our results with those obtained from various phenomenological models, as presented in Table~\ref{tab:comparison}. Furthermore, our numerical results for the $\langle\sin(2\phi)\rangle$ azimuthal asymmetry indicate a sizable signal at both EIC and EicC kinematics, highlighting its potential as a probe of the quark canonical OAM of the proton. We find that the $T$-even component of the OAM-sensitive GTMD, i.e., $F_{1,4}^{e}$, plays a crucial role in determining the predicted asymmetry. Its inclusion leads to a marked change in both the sign and kinematic dependence of the asymmetry, demonstrating the significant influence of $F_{1,4}^{e}$ and highlighting the sensitivity of this observable to the canonical quark OAM contribution.

In addition to the azimuthal asymmetry, we investigated the unpolarized cross-section at EIC and EicC kinematics. We found that the cross-section increases monotonically with $\xi$ in both kinematic regimes, with its magnitude being substantially larger at EicC than at EIC. Moreover, we also investigated the unpolarized cross-section in the  limit $\boldsymbol{\Delta}_{\perp}\to 0$ at both EIC and EicC kinematics, where it receives contributions solely from the helicity-flip GTMDs $F_{1,2}^\nu$ and $G_{1,2}^\nu$. In the forward limit, these distributions are related to the quark Sivers and worm-gear TMDs, respectively. This feature offers an unconventional opportunity to access information on these distributions without requiring a transversely polarized proton target.

To assess the phenomenological reliability of our model, we further compared our predictions with the existing CLAS measurements of the unpolarized cross-section~\cite{CLAS:2014jpc}. For an unpolarized target, the measured cross-section receives contributions from transversely and longitudinally polarized virtual photons and can be expressed as $\frac{{\rm d}\sigma}{{\rm d}t}=\frac{{\rm d}\sigma_T}{{\rm d}t}+a\frac{{\rm d}\sigma_L}{{\rm d}t}$. Within our model, the longitudinal cross-section receives a leading-twist contribution from the helicity-dependent GPDs $\widetilde{H}$ and $\widetilde{E}$~\cite{Vanderhaeghen:1999xj}, both of which are calculated within our model~\cite{Maji:2017ill}. Our results show good overall agreement with the CLAS data~\cite{CLAS:2014jpc}, with a slight underestimation in the large-momentum-transfer region. Furthermore, we find that the longitudinal contribution is negligibly small over the entire kinematic range considered, consistent with the phenomenological findings reported in Ref.~\cite{Goloskokov:2022rtb}. This indicates that the cross-section is predominantly governed by the transverse contribution, which arises at the twist-3 level. Overall, the agreement with the existing CLAS measurements supports the applicability of our model to the study of exclusive $\pi^0$ production and highlights its potential for probing the quark canonical OAM distribution of the proton through the $\langle\sin(2\phi)\rangle$ azimuthal asymmetry at future EIC and EicC experiments.

\begin{acknowledgments}
The authors wish to thank Yang Li, Shohini Bhattacharya, Chandan Mondal, Dipankar Chakrabarti, and Asmita Mukherjee for illuminating discussions carried out during the course of this work. B.G. also thanks to Xiangdong Ji for fruitful discussion during the HuaDa QCD School at CCNU, Wuhan. The work of B.G. is supported by the National Natural Science Foundation of China (NSFC) under Grant No. 125B2111.
\end{acknowledgments}
\appendix
\section{Light-front spinor}
\label{eq:Light-front spinor}
The Dirac LF-spinor components for helicity $\lambda \in \{+,-\}$ are given as  
\begin{equation}
u(p,+)
=
\frac{1}{\sqrt{2p^+}}
\begin{pmatrix}
p^+ + m_F \\
p^1 + i p^2 \\
p^+ - m_F \\
p^1 + i p^2
\end{pmatrix},\qquad
u(p,-)
=
\frac{1}{\sqrt{2p^+}}
\begin{pmatrix}
-p^1 + i p^2 \\
p^+ + m_F \\
p^1 - i p^2 \\
-p^+ + m_F
\end{pmatrix}.
\end{equation}
with $m_F$ being the mass of the fermion. Using the kinematics given in Eqs.~\eqref{eq:initial_momentum_of_P} and \eqref{eq:finial_momentum_of_P}, one can find out the spinors $u(P',\lambda')$ and $u(P'',\lambda'')$ and compute the matrix elements of $\bar{u}(p'',\lambda'')\Gamma u(p',\lambda')$, where $\Gamma \in \{ \gamma^+, \gamma^+\gamma_5\}$ represents the Dirac matrix structure for unpolarized and longitudinal polarized quarks.

\section{Analytical expression for $F_{1,3}$ and $G_{1,3}$}
\label{eq:F13andG13}

For completeness, we list the analytical expressions  of $T$-even and $T$-odd GTMDs  $F_{1,3}$ and $G_{1,3}$ below 

(i) $T$-even

\begin{equation}
\begin{aligned}
F_{1,3}^{(e)\nu}\left(x,\xi,\mathbf{p}_{\perp},\mathbf{\Delta}_{\perp},
\mathbf{p}_{\perp}\cdot\mathbf{\Delta}_{\perp}\right)
={}&N_{F13}^{\nu}\frac{1}{16\pi^{3}}
\frac{(1-x)}{\sqrt{1-\xi^{2}}}
\frac{1}{2}
\left[
\frac{A_{1}^{\nu}(x'')A_{2}^{\nu}(x')}
{x'(1+\xi)}
+
\frac{A_{2}^{\nu}(x'')A_{1}^{\nu}(x')}
{x''(1-\xi)}
\right]
\\
&\quad\times
\exp\left[
-\tilde{a}(x'')\mathbf{p''}_{\perp}^{2}
-\tilde{a}(x')\mathbf{p'}_{\perp}^{2}
\right]
\\
&\quad
+\frac{1}{2(1-\xi^{2})}
F_{1,1}^{(e)\nu}
\\
&\quad
+\frac{1}{2M^{2}}
\frac{\xi}{1-\xi^{2}}
\left(\mathbf{p}_{\perp}\!\cdot\!\mathbf{\Delta}_{\perp}\right)
F_{1,4}^{(e)\nu},
\label{Eq:T-even_F13}
\end{aligned}
\end{equation}

\begin{equation}
\begin{aligned}
G_{1,3}^{(e)\nu}\left(x,\xi,\mathbf{p}_{\perp},\mathbf{\Delta}_{\perp},
\mathbf{p}_{\perp}\cdot\mathbf{\Delta}_{\perp}\right)
={}&N_{G13}^{\nu}\frac{1}{16\pi^{3}}
\frac{(1-x)}{(1-\xi^{2})^{1/2}}
\frac{1}{2}
\left[
\frac{A_{1}^{\nu}(x')A_{2}^{\nu}(x'')}{x''(1+\xi)}
-
\frac{A_{2}^{\nu}(x')A_{1}^{\nu}(x'')}{x'(1-\xi)}
\right]
\\
&\quad\times
\exp\left[
-\tilde{a}(x'')\mathbf{p''}_{\perp}^{2}
-\tilde{a}(x')\mathbf{p'}_{\perp}^{2}
\right]
\\
&\quad+
\frac{\xi}{2(1-\xi^{2})}
G_{1,4}^{(e)\nu}-\frac{\mathbf{p}_{\perp}\cdot\mathbf{\Delta}_{\perp}}{2(1-\xi^2)M^2}G_{1,1}^{(e)\nu}\,.
\label{eq:T-even_G13}
\end{aligned}
\end{equation}

(ii) $T$-odd

\begin{equation}
\begin{aligned}
F_{1,3}^{(o)\nu}\left(x,\xi,\mathbf{p}_{\perp},\mathbf{\Delta}_{\perp},
\mathbf{p}_{\perp}\cdot\mathbf{\Delta}_{\perp}\right)
={}&N_{F13}^{\nu}\frac{1}{16\pi^{3}}
\frac{1}{\sqrt{1-\xi^{2}}}
\frac{(1-x)}{2}
\Bigg[
\left(\chi'_2-\chi''_1\right)
\frac{A_1^{\nu}(x'')A_2^{\nu}(x')}
{x'(1+\xi)}
\\
&\qquad\qquad
+\left(\chi'_1-\chi''_2\right)
\frac{A_2^{\nu}(x'')A_1^{\nu}(x')}
{x''(1-\xi)}
\Bigg]
\\
&\quad\times
\exp\left[
-\tilde{a}(x'')\mathbf{p''}_{\perp}^{2}
-\tilde{a}(x')\mathbf{p'}_{\perp}^{2}
\right]
\\
&\quad
+\frac{1}{2(1-\xi^{2})}
F_{1,1}^{(o)\nu}
\\
&\quad
+\frac{1}{2M^{2}}
\frac{\xi}{1-\xi^{2}}
\left(\mathbf{p}_{\perp}\!\cdot\!\mathbf{\Delta}_{\perp}\right)
F_{1,4}^{(o)\nu},
\label{eq:Eq:T-odd_F13}
\end{aligned}
\end{equation}

\begin{equation}
\begin{aligned}
G_{1,3}^{(o)\nu}\left(x,\xi,\mathbf{p}_{\perp},\mathbf{\Delta}_{\perp},
\mathbf{p}_{\perp}\cdot\mathbf{\Delta}_{\perp}\right)
={}&N_{G13}^{\nu}\frac{1}{16\pi^{3}}
\frac{(1-x)}{(1-\xi^{2})^{1/2}}
\frac{1}{2}
\left[
\frac{A_{1}^{\nu}(x')A_{2}^{\nu}(x'')}{x''(1+\xi)}\big(\chi_{1}'-\chi_{2}''\big)
-
\frac{A_{2}^{\nu}(x')A_{1}^{\nu}(x'')}{x'(1-\xi)}\big(\chi_{2}'-\chi_{1}''\big)
\right]
\\
&\quad\times
\exp\left[
-\tilde{a}(x'')\mathbf{p''}_{\perp}^{2}
-\tilde{a}(x')\mathbf{p'}_{\perp}^{2}
\right]
\\
&\quad+
\frac{\xi}{2(1-\xi^{2})}
G_{1,4}^{(o)\nu}-\frac{\mathbf{p}_{\perp}\cdot\mathbf{\Delta}_{\perp}}{2(1-\xi^2)M^2}G_{1,1}^{(o)\nu}\,.
\label{eq:T-even_G13}
\end{aligned}
\end{equation}
with the normalization constants given by

\begin{equation}
    N^{\nu}_{F_{13}}, N^{\nu}_{G_{13}}
=
\left(
C_S^2N_S^2
-\frac13 C_A^2N_0^2
\right)^\nu.
\end{equation}
and the parameterized function is given by 

\begin{equation}
A_i^{\nu}(x)
=
\frac{4\pi}{\kappa}
\sqrt{\frac{\log(1/x)}{1-x}}
\,x^{a_i^{\nu}}(1-x)^{b_i^{\nu}},
\label{eq:parameterized_function1}
\end{equation}

\begin{equation}
\widetilde{a}(x)
=
\frac{\log(1/x)}
{2\kappa^2(1-x)^2},
\end{equation}

\begin{equation}
    \chi_1' -\chi_1''=\frac{C_F\alpha_s}{2}\bigg[\log\bigg(1+\frac{\mathbf{p}_{\perp}^{'2}}{B(x')}\bigg)-\log\bigg(1+\frac{\mathbf{p}_{\perp}^{''2}}{B(x'')}\bigg)\bigg],
\end{equation}

\begin{equation}
    \chi_2' -\chi_2''=-\frac{C_F\alpha_s}{2}\bigg[\frac{B(x')}{\mathbf{p}_{\perp}^{'2}}\log\bigg(1+\frac{\mathbf{p}_{\perp}^{'2}}{B(x')}\bigg)-\frac{B(x'')}{\mathbf{p}_{\perp}^{''2}}\log\bigg(1+\frac{\mathbf{p}_{\perp}^{''2}}{B(x'')}\bigg)\bigg],
\end{equation}

\begin{equation}
    \chi_1'' -\chi_2'=\frac{C_F\alpha_s}{2}\bigg[\log\bigg(1+\frac{\mathbf{p}_{\perp}^{''2}}{B(x'')}\bigg)+\frac{B(x')}{\mathbf{p}_{\perp}^{'2}}\log\bigg(1+\frac{\mathbf{p}_{\perp}^{'2}}{B(x')}\bigg)\bigg],
\end{equation}

\begin{equation}
    \chi_2'' -\chi_1'=-\frac{C_F\alpha_s}{2}\bigg[\frac{B(x'')}{\mathbf{p}_{\perp}^{''2}}\log\bigg(1+\frac{\mathbf{p}_{\perp}^{''2}}{B(x'')}\bigg)+\log\bigg(1+\frac{\mathbf{p}_{\perp}^{'2}}{B(x')}\bigg)\bigg].
    \label{eq:parameterized_function2}
\end{equation}

\section{Longitudinal virtual-photon contribution to $\pi^0$ production}
\label{eq:Longitudinal virtual-photon contribution to pi0 production}

In this appendix, we describe the framework used to compute the cross-section for
exclusive $\pi^0$ production initiated by a longitudinally polarized virtual photon,
which is implemented in the main text (see Fig.~\ref{fig:unpolarized cross_section JLab}), namely
\begin{equation}
    \gamma^{*}_{L} + p(P', \lambda') \;\to\; \pi^{0} + p(P'', \lambda'') \, .
    \label{eq:process_gammaL}
\end{equation}

Following Ref.~\cite{Vanderhaeghen:1999xj}, the collinear-factorized
amplitude for a longitudinally polarized virtual photon is
\begin{equation}
\begin{split}
    \mathcal{M}^{L}_{\pi^0} = {} & -ie\,\frac{4}{9}\,\frac{f_{\pi}}{Q}
    \left[\int_{0}^{1} dz\,\frac{\Phi_{\pi}(z)}{z}\right]
    \frac{1}{2}\,(4\pi\alpha_{s})  \left\{\widetilde{\mathcal{H}}_{\pi^{0}}\,\bar{u}(P'', \lambda'')\,\slashed{n}\,\gamma_{5}\,u(P', \lambda')
    + \widetilde{\mathcal{E}}_{\pi^{0}}\,\bar{u}(P'', \lambda'')\,\gamma_{5}\,\frac{\Delta\cdot n}{2M}\,u(P',\lambda') \right\}\,.
\end{split}
\label{eq:amplitude_L}
\end{equation}
where 

\begin{align}
    \widetilde{\mathcal{H}}_{\pi^{0}}
    &= \int_{-1}^{1} dx\,\frac{1}{\sqrt{2}}
    \left( e_{u}\widetilde{H}^{u} - e_{d}\widetilde{H}^{d} \right)
    \left\{ \frac{1}{x-\xi+i\epsilon} + \frac{1}{x+\xi-i\epsilon} \right\},
    \label{eq:A_pi0p} \\
     \widetilde{\mathcal{E}}_{\pi^{0}}
    &= \int_{-1}^{1} dx\,\frac{1}{\sqrt{2}}
    \left( e_{u}\widetilde{E}^{u} - e_{d}\widetilde{E}^{d} \right)
    \left\{ \frac{1}{x-\xi+i\epsilon} + \frac{1}{x+\xi-i\epsilon} \right\}.
    \label{eq:B_pi0p}
\end{align}
Here, $e_u=+\frac{2}{3}$ and $e_d=-\frac{1}{3}$ denote the  charges of the up and down quarks, respectively, while $\widetilde{H}$ and $\widetilde{E}$ represent the helicity-dependent, chiral-even generalized parton distributions (GPDs). Since our model incorporates only the valence-quark degrees of freedom, the integration over $x$ is restricted to the DGLAP region, $\xi < x \leq 1$. The analytical expressions and detailed structure of the GPDs employed in our calculations are given in Ref.~\cite{Maji:2017ill}. The following kinematic variables are used for the longitudinal virtual photon contribution to $\pi^0$ production: $\Delta=P''-P'$ denotes the momentum transfer, $\overline{P}=(P'+P'')/2$ is the average nucleon momentum, and $n$ is a light-like vector satisfying $n^2=0$ and $\overline{P}\cdot n=1$. The skewness parameter is defined as $\xi=-\Delta\cdot n/2$. For on-shell nucleons, the invariant momentum transfer is given by
\begin{equation}
    t=-\frac{4\xi^2M^2+\boldsymbol{\Delta}_{\perp}^{2}}{1-\xi^2}.
\end{equation}

The longitudinal cross-section for the exclusive electroproduction process $\gamma_L^* p \rightarrow \pi^0 p$ is expressed in terms of the differential two-body cross-section as

\begin{equation}
\frac{d\sigma_L}{dt} = \frac{1}{16\pi (W^2 - M^2)\, \sqrt{\Lambda(W^2, -Q^2, M^2)}} \, \frac{1}{2} \sum_{\lambda'} \sum_{\lambda''} \left| \mathcal{M}^L(\lambda_{\pi^0{}} = 0, \lambda''; \lambda') \right|^2\,.
\end{equation}

By substituting the amplitude for a longitudinally polarized virtual photon from Eq.~\eqref{eq:amplitude_L} into the above expression and summing over the initial and final proton spin states, we obtain

\begin{equation}
\frac{d\sigma_L^{\pi^0}}{dt} = \frac{64\pi^2\,\alpha_{em} \alpha_s^2  f_{\pi}^2}{81\, Q^2 \left(W^2 - M^2\right) \sqrt{\Lambda\!\left(W^2, -Q^2, M^2\right)}} \left| \int_0^1 dz\, \frac{\Phi_\pi(z)}{z} \right|^2 \left[ \left(1 - \xi^2\right) \left|\widetilde{\mathcal{H}}_{\pi^0}\right|^2 - 2\xi^2\, \mathrm{Re}\!\left( \widetilde{\mathcal{H}}_{\pi^0} \widetilde{\mathcal{E}}_{\pi^0}^{*} \right) - \frac{\xi^2\, t}{4 M^2} \left|\widetilde{\mathcal{E}}_{\pi^0}\right|^2 \right] .
\end{equation}

For the numerical evaluation of the longitudinal cross-section, we use the asymptotic pion distribution amplitude (DA), $\Phi_\pi(z) = 6z(1-z)$, the same choice adopted for the transverse cross-section in the main text. Alternatively, $\sigma_L$ can be computed with  existing code such as the PARtonic Tomography Of Nucleon Software (PARTONS)~\cite{Berthou:2015oaw}.

\bibliography{ref.bib}

\end{document}